\documentclass[a4paper,UKenglish,numberwithinsect,cleveref]{lipics-v2021}
\hideLIPIcs
\nolinenumbers

\usepackage{virginialake}
\vlnosmallleftlabels
\vlnostructuressyntax
\usepackage{tikz}
\usepackage[shortlabels]{enumitem}
\usepackage{colonequals} 

\newcommand{\qquand}{\qquad\mbox{and}\qquad}
\newcommand{\proviso}[1]{\mbox{\scriptsize #1}}
\newcommand{\defn}[1]{{\textit{\textbf{#1}}\/}}

\makeatletter
\let\lipicsnewtheorem\newtheorem
\def\newtheorem#1{\@ifundefined{#1}{\lipicsnewtheorem{#1}}{\skip@newtheorem}}
\def\skip@newtheorem{\@ifnextchar[{\skip@newtheorem@a}{\skip@newtheorem@b}}
\def\skip@newtheorem@a[#1]#2{}
\def\skip@newtheorem@b#1{\@ifnextchar[{\skip@newtheorem@c}{}}
\def\skip@newtheorem@c[#1]{}
\makeatother

\theoremstyle{definition}
\newtheorem{notation}[theorem]{Notation}
\newtheorem{construction}[theorem]{Construction}
\newtheorem{algorithm}[theorem]{Algorithm}

\newcommand{\fm}{{\mathfrak m}}

\def\Nat{\mathbb{N}}

\def\K{\mathsf{K}}

\def\set#1{\{#1\}}

\def\tuple#1{\langle#1\rangle}

\def\grammareq {\mathrel{\raise.4pt\hbox{::}{=}}}%

\newcommand{\dotto}[1][]{\mathrel{\!\xy\ar@{.>}^-{#1}(5,0)\endxy\!}}
\newcommand{\solto}[1][]{\mathrel{\!\xy\ar@{->}^-{#1}(5,0)\endxy\!}}
\newcommand{\longsolto}[1][]{\mathrel{\!\xy\ar@{->}^-{#1}(11,0)\endxy\!}}
\newcommand{\longdotto}[1][]{\mathrel{\!\xy\ar@{.>}^-{#1}(11,0)\endxy\!}}
\newcommand{\xldotto}[2][]{\mathrel{\!\xy\ar@{.>}^-{#1}(#2,0)\endxy\!}}

\def\cutr{\mathsf{cut}}

\newbox\cutbox
\newdimen\cutwd
\newdimen\cutht
\newdimen\cutdp
\def\ccut{%
  \setbox\cutbox\hbox{$\lozenge$}
  \cutwd=\wd\cutbox
  \cutht=\ht\cutbox
  \cutdp=\dp\cutbox
  \setbox\cutbox\hbox to\cutwd{\hss\vrule width.3pt height\cutht depth\cutdp\hss}
  \mathbin{\lozenge\hskip-\cutwd\copy\cutbox}}
\def\scriptcut{%
  \setbox\cutbox\hbox{$\scriptstyle\lozenge$}
  \cutwd=\wd\cutbox
  \cutht=\ht\cutbox
  \cutdp=\dp\cutbox
  \setbox\cutbox\hbox to\cutwd{\hss\vrule width.3pt height\cutht depth\cutdp\hss}
  \mathord{\lozenge\hskip-\cutwd\copy\cutbox}}

\def\vccut{%
  \setbox\cutbox\hbox{$\lozenge$}
  \cutwd=\wd\cutbox
  \cutht=\ht\cutbox
  \cutdp=\dp\cutbox
  \setbox\cutbox\hbox to\cutwd{\hss\hskip.3pt\vrule width.3pt height\cutht depth\cutdp\hss}
  \mathbin{\lozenge\hskip-\cutwd\copy\cutbox}}

\def\lrgldel {\mathchoice{(}{(}{\langle}{\langle}}%
\def\lrgrdel {\mathchoice{)}{)}{\rangle}{\rangle}}%
\def\aprldel {\mathchoice
    {\mathopen {\setbox0=\hbox{$\displaystyle     \lrgldel$}\hbox to\wd0
                         {\hfil$\displaystyle     (       $\hfil}}}%
    {\mathopen {\setbox0=\hbox{$\textstyle        \lrgldel$}\hbox to\wd0
                         {\hfil$\textstyle        (        $\hfil}}}%
    {\mathopen {\setbox0=\hbox{$\scriptstyle      \lrgldel$}\hbox to\wd0
                         {\hfil$\scriptstyle      (        $\hfil}}}%
    {\mathopen {\setbox0=\hbox{$\scriptscriptstyle\lrgldel$}\hbox to\wd0
                         {\hfil$\scriptscriptstyle(        $\hfil}}}}%
\def\aprrdel {\mathchoice
    {\mathclose{\setbox0=\hbox{$\displaystyle     \lrgrdel$}\hbox to\wd0
                         {\hfil$\displaystyle     )       $\hfil}}}%
    {\mathclose{\setbox0=\hbox{$\textstyle        \lrgrdel$}\hbox to\wd0
                         {\hfil$\textstyle        )        $\hfil}}}%
    {\mathclose{\setbox0=\hbox{$\scriptstyle      \lrgrdel$}\hbox to\wd0
                         {\hfil$\scriptstyle      )        $\hfil}}}%
    {\mathclose{\setbox0=\hbox{$\scriptscriptstyle\lrgrdel$}\hbox to\wd0
                         {\hfil$\scriptscriptstyle)        $\hfil}}}}%
\def\seqldel {\mathchoice
    {\mathopen {\setbox0=\hbox{$\displaystyle     \lrgldel$}\hbox to\wd0
                         {\hfil$\displaystyle     \langle  $\hfil}}}%
    {\mathopen {\setbox0=\hbox{$\textstyle        \lrgldel$}\hbox to\wd0
                         {\hfil$\textstyle        \langle  $\hfil}}}%
    {\mathopen {\setbox0=\hbox{$\scriptstyle      \lrgldel$}\hbox to\wd0
                         {\hfil$\scriptstyle      \langle  $\hfil}}}%
    {\mathopen {\setbox0=\hbox{$\scriptscriptstyle\lrgldel$}\hbox to\wd0
                         {\hfil$\scriptscriptstyle\langle  $\hfil}}}}%
\def\seqrdel {\mathchoice
    {\mathclose{\setbox0=\hbox{$\displaystyle     \lrgrdel$}\hbox to\wd0
                         {\hfil$\displaystyle     \rangle  $\hfil}}}%
    {\mathclose{\setbox0=\hbox{$\textstyle        \lrgrdel$}\hbox to\wd0
                         {\hfil$\textstyle        \rangle  $\hfil}}}%
    {\mathclose{\setbox0=\hbox{$\scriptstyle      \lrgrdel$}\hbox to\wd0
                         {\hfil$\scriptstyle      \rangle  $\hfil}}}%
    {\mathclose{\setbox0=\hbox{$\scriptscriptstyle\lrgrdel$}\hbox to\wd0
                         {\hfil$\scriptscriptstyle\rangle  $\hfil}}}}%
\def\parldel {\mathchoice
    {\mathopen {\setbox0=\hbox{$\displaystyle     \lrgldel$}\hbox to\wd0
                         {\hfil$\displaystyle     [       $\hfil}}}%
    {\mathopen {\setbox0=\hbox{$\textstyle        \lrgldel$}\hbox to\wd0
                         {\hfil$\textstyle        [        $\hfil}}}%
    {\mathopen {\setbox0=\hbox{$\scriptstyle      \lrgldel$}\hbox to\wd0
                         {\hfil$\scriptstyle      [        $\hfil}}}%
    {\mathopen {\setbox0=\hbox{$\scriptscriptstyle\lrgldel$}\hbox to\wd0
                         {\hfil$\scriptscriptstyle[        $\hfil}}}}%
\def\parrdel {\mathchoice
    {\mathclose{\setbox0=\hbox{$\displaystyle     \lrgrdel$}\hbox to\wd0
                         {\hfil$\displaystyle     ]       $\hfil}}}%
    {\mathclose{\setbox0=\hbox{$\textstyle        \lrgrdel$}\hbox to\wd0
                         {\hfil$\textstyle        ]        $\hfil}}}%
    {\mathclose{\setbox0=\hbox{$\scriptstyle      \lrgrdel$}\hbox to\wd0
                         {\hfil$\scriptstyle      ]        $\hfil}}}%
    {\mathclose{\setbox0=\hbox{$\scriptscriptstyle\lrgrdel$}\hbox to\wd0
                         {\hfil$\scriptscriptstyle]        $\hfil}}}}%

\def\eightpoint{\small}                         
\def\pluldel {\mathchoice
   {\mathopen {\setbox0=\hbox{$\displaystyle     \lrgldel$}\hbox to\wd0
                        {\hfil$\displaystyle     [       $\hfil}%
                        \kern-\wd0\hbox to\wd0
                        {\hss$\vcenter{\hbox{\eightpoint$\scriptscriptstyle\bullet$}}$\hss}}}%
   {\mathopen {\setbox0=\hbox{$\textstyle        \lrgldel$}\hbox to\wd0
                        {\hfil$\textstyle        [       $\hfil}%
                        \kern-\wd0\hbox to\wd0
                        {\hss$\vcenter{\hbox{\eightpoint$\scriptscriptstyle\bullet$}}$\hss}}}%
   {\mathopen {\setbox0=\hbox{$\scriptstyle      \lrgldel$}\hbox to\wd0
                        {\hfil$\scriptstyle      [       $\hfil}%
                        \kern-\wd0\hbox to\wd0
                        {\hss$\raise.1ex\hbox{\eightpoint$\scriptscriptstyle\bullet$}$\hss}}}%
   {\mathopen {\setbox0=\hbox{$\scriptscriptstyle\lrgldel$}\hbox to\wd0
                        {\hfil$\scriptscriptstyle[       $\hfil}%
                        \kern-\wd0\hbox to\wd0
                        {\hss$\raise.03ex\hbox{\eightpoint$\scriptscriptstyle\bullet$}$\hss}}}}%
\def\plurdel {\mathchoice
   {\mathclose{\setbox0=\hbox{$\displaystyle     \lrgldel$}\hbox to\wd0
                        {\hfil$\displaystyle     ]       $\hfil}%
                        \kern-\wd0\hbox to\wd0
                        {\hss$\vcenter{\hbox{\eightpoint$\scriptscriptstyle\bullet$}}$\hss}}}%
   {\mathclose{\setbox0=\hbox{$\textstyle        \lrgldel$}\hbox to\wd0
                        {\hfil$\textstyle        ]       $\hfil}%
                        \kern-\wd0\hbox to\wd0
                        {\hss$\vcenter{\hbox{\eightpoint$\scriptscriptstyle\bullet$}}$\hss}}}%
   {\mathclose{\setbox0=\hbox{$\scriptstyle      \lrgldel$}\hbox to\wd0
                        {\hfil$\scriptstyle      ]       $\hfil}%
                        \kern-\wd0\hbox to\wd0
                        {\hss$\raise.1ex\hbox{\eightpoint$\scriptscriptstyle\bullet$}$\hss}}}%
   {\mathclose{\setbox0=\hbox{$\scriptscriptstyle\lrgldel$}\hbox to\wd0
                        {\hfil$\scriptscriptstyle]       $\hfil}%
                        \kern-\wd0\hbox to\wd0
                        {\hss$\raise.03ex\hbox{\eightpoint$\scriptscriptstyle\bullet$}$\hss}}}}%
\def\witldel {\mathchoice
   {\mathopen {\setbox0=\hbox{$\displaystyle     \lrgldel$}\hbox to\wd0
                        {\hfil$\displaystyle     (       $\hfil}%
                        \kern-\wd0\hbox to\wd0
                        {\hss$\vcenter{\hbox{\eightpoint$\scriptscriptstyle\bullet\mkern3.2mu$}}$\hss}}}%
   {\mathopen {\setbox0=\hbox{$\textstyle        \lrgldel$}\hbox to\wd0
                        {\hfil$\textstyle        (       $\hfil}%
                        \kern-\wd0\hbox to\wd0
                        {\hss$\vcenter{\hbox{\eightpoint$\scriptscriptstyle\bullet\mkern3.2mu$}}$\hss}}}%
   {\mathopen {\setbox0=\hbox{$\scriptstyle      \lrgldel$}\hbox to\wd0
                        {\hfil$\scriptstyle      (       $\hfil}%
                        \kern-\wd0\hbox to\wd0
                        {\hss$\raise.1ex\hbox{\eightpoint$\scriptscriptstyle\bullet\mkern3.2mu$}$\hss}}}%
   {\mathopen {\setbox0=\hbox{$\scriptscriptstyle\lrgldel$}\hbox to\wd0
                        {\hfil$\scriptscriptstyle(       $\hfil}%
                        \kern-\wd0\hbox to\wd0
                        {\hss$\raise.03ex\hbox{\eightpoint$\scriptscriptstyle\bullet\mkern3.2mu$}$\hss}}}}%
\def\witrdel {\mathchoice
   {\mathclose{\setbox0=\hbox{$\displaystyle     \lrgldel$}\hbox to\wd0
                        {\hfil$\displaystyle     )       $\hfil}%
                        \kern-\wd0\hbox to\wd0
                        {\hss$\vcenter{\hbox{\eightpoint$\scriptscriptstyle\mkern3.2mu\bullet$}}$\hss}}}%
   {\mathclose{\setbox0=\hbox{$\textstyle        \lrgldel$}\hbox to\wd0
                        {\hfil$\textstyle        )       $\hfil}%
                        \kern-\wd0\hbox to\wd0
                        {\hss$\vcenter{\hbox{\eightpoint$\scriptscriptstyle\mkern3.2mu\bullet$}}$\hss}}}%
   {\mathclose{\setbox0=\hbox{$\scriptstyle      \lrgldel$}\hbox to\wd0
                        {\hfil$\scriptstyle      )       $\hfil}%
                        \kern-\wd0\hbox to\wd0
                        {\hss$\raise.1ex\hbox{\eightpoint$\scriptscriptstyle\mkern3.2mu\bullet$}$\hss}}}%
   {\mathclose{\setbox0=\hbox{$\scriptscriptstyle\lrgldel$}\hbox to\wd0
                        {\hfil$\scriptscriptstyle)       $\hfil}%
                        \kern-\wd0\hbox to\wd0
                        {\hss$\raise.03ex\hbox{\eightpoint$\scriptscriptstyle\mkern3.2mu\bullet$}$\hss}}}}%

\newbox\ldelbox
\setbox\ldelbox=\hbox{$\lrgldel$}

\newbox\rdelbox
\setbox\rdelbox=\hbox{$\lrgrdel$}

\def\qquand {\qquad\mbox{and}\qquad}%
\def\qquand {\qquad\mbox{and}\qquad}%

\def\clap#1{\hbox to 0pt{\hss#1\hss}}
\def\sqlap#1{\hbox to .5em{\hss#1\hss}}
\def\qlap#1{\hbox to 1em{\hss#1\hss}}
\def\qqlap#1{\hbox to 2em{\hss#1\hss}}
\def\qqqlap#1{\hbox to 3em{\hss#1\hss}}
\def\qqqqlap#1{\hbox to 4em{\hss#1\hss}}
\def\qqqqqlap#1{\hbox to 5em{\hss#1\hss}}
\def\qqqqqqlap#1{\hbox to 6em{\hss#1\hss}}
\def\qqqqqqqlap#1{\hbox to 7em{\hss#1\hss}}
\def\qqqqqqqqlap#1{\hbox to 8em{\hss#1\hss}}
\def\qqqqqqqqqlap#1{\hbox to 9em{\hss#1\hss}}
\newcommand{\wlap}[2][10ex]{\hbox to#1{\hss#2\hss}}

\newcommand{\wlapm}[2][10ex]{\hbox to#1{\hss$#2$\hss}}
\def\rlapm#1{\hbox to 0pt{$#1$\hss}}
\def\llapm#1{\hbox to 0pt{\hss$#1$}}

\newcommand{\vclap}[2][0pt]{\hbox to #1{\hss#2\hss}}
\newcommand{\vclapm}[2][0pt]{\hbox to #1{\hss$#2$\hss}}

\def\interdisplayskip{.5ex}
\newskip\mydisplaywidth
\newcommand{\twolinedisplay}[3][10pt]{%
  \mydisplaywidth=\displaywidth
  \advance\mydisplaywidth-#1
  \begin{array}{c}
    \clap{\hbox to\mydisplaywidth{$\displaystyle#2$\hss}}\\[\interdisplayskip]
    \clap{\hbox to\mydisplaywidth{\hss$\displaystyle#3$}}
  \end{array}
}

\let\newtheorem\lipicsnewtheorem

\crefname{construction}{Construction}{Constructions}
\crefname{notation}{Notation}{Notations}
\crefname{step}{Step}{Steps}                 
\crefname{case}{Case}{Cases}                 
\crefname{condition}{Condition}{Conditions}  
\creflabelformat{condition}{#2(#1)#3}

\definecolor{notgreen}{rgb}{.1,.6,.1}

\usepackage{needspace}
\usetikzlibrary{arrows.meta,calc,positioning,backgrounds,shapes.geometric}
\setlist[enumerate]{leftmargin=*}

\newcommand{\LP}{\sqset P}                                       
\newcommand{\LX}{\lbs{\mathcal X_{\mathcal P}}}                  
\newcommand{\hm}{{\color{black}\mathsf{h}}}                      
\newcommand{\hmof}[1]{\hm(\lb{#1})}
\newcommand{\cm}{{\color{black}\mathsf{m}}}                      
\newcommand{\cmof}[1]{\cm(\lb{#1})}
\newcommand{\treeofm}[1]{\mathsf{T}(\cmof{#1})}                  
\newcommand{\into}{\sqsubseteq}                                  
\newcommand{\ninto}{\not\sqsubseteq}
\newcommand{\peq}{\mathrel{\approx_{\mathcal P}}}
\newcommand{\pdesc}{\mathrel{\vartriangleleft_{\mathcal P}}}    
\newcommand{\npdesc}{\mathrel{\ntriangleleft_{\mathcal P}}}
\newcommand{\treeofp}[1]{\treeofy[\mathord+]{#1}}                
\newcommand{\treeofpm}[1]{\mathsf{T}^{\mathord+}(\cmof{#1})}     
\tikzset{
  nd/.style={circle,draw,semithick,fill=white,inner sep=0pt,minimum size=5.5mm,font=\small},
  Rr/.style={->,semithick}, Ff/.style={->,semithick,dashed}, Bf/.style={->,semithick,dashed,BrickRed},
  fm/.style={font=\footnotesize,inner sep=1.5pt}, st/.style={font=\small},
}

\newcommand*{\Atms}{\mathcal{A}}

\newcommand*{\AND}{\mathbin{\wedge}}
\newcommand*{\OR}{\mathbin{\vee}}
\newcommand*{\BOX}{\mathord{\Box}}
\newcommand*{\DIA}{\mathord{\Diamond}}

\renewcommand{\fm}[1]{{\color{notgreen}#1}}
\newcommand*{\lb}[1]{{\color{blue}#1}}
\newcommand*{\lbs}[1]{{\color{blue}#1}}
\newcommand*{\rel}{R}
\newcommand*{\labels}[2]{\lb{#1}\mathord{:}\fm{#2}}
\newcommand*{\accs}[2]{\lb{#1}R\lb{#2}}
\newcommand{\grel}[1]{R_{\sq #1}}
\newcommand{\srel}[1]{\mathbin{\rel_{\sq #1}}}
\newcommand*{\accsq}[2]{\lb{#1}\srel{G}\lb{#2}}
\newcommand{\labelsof}[1]{\ell(\sq #1)}

\newcommand*{\rn}[1]  {\ensuremath{\mathsf{#1}}}
\newcommand*{\lab}{\mathsf{lab}}
\newcommand*{\labrn}[2][]  {\rn{#2}_{#1}}

\newcommand{\M}{\mathfrak{M}}
\newcommand{\F}{\mathfrak{F}}
\newcommand{\force}[3]{#1,\lb{#2}\Vdash\fm{#3}}
\newcommand{\nforce}[3]{#1,\lb{#2}\not\Vdash\fm{#3}}

\def\tuple#1{\langle#1\rangle}
\newcommand{\treeofy}[2][]{\mathsf{T^{#1}}(\lb{#2})}
\newcommand{\lbeq}{\sim}
\newcommand{\lbleq}{\lesssim}

\newif\ifgreeksequents
\greeksequentstrue
\newcommand{\greeksq}[2]{\expandafter\newcommand\csname greeksq#1\endcsname{#2}}
\greeksq G{\varGamma}
\greeksq H{\varDelta}
\greeksq K{\varTheta}
\greeksq L{\varLambda}
\greeksq D{\varSigma}
\DeclareRobustCommand{\sq}[1]{\ifgreeksequents
  \ifcsname greeksq#1\endcsname\csname greeksq#1\endcsname\else\mathcal{#1}\fi
  \else\mathcal{#1}\fi}
\newcommand{\sqset}[1]{\rlap{$\mathcal{#1}$}\mkern0.75mu\mathcal{#1}}
\newcommand{\sizeof}[1]{\left|#1\right|}
\newcommand{\modelof}[1]{\M_{\sq #1}}

\newcommand{\nop}[1]{\bar{#1}}
\newcommand{\axr}{\labrn{ax}}
\newcommand{\ssatr}{\mathsf{s}\text{-}\mathsf{sat}}

\newcommand*{\ax}[1]{\mathsf{#1}}
\newcommand*{\ISfour}{\mathsf{IS4}}
\newcommand*{\IKfour}{\mathsf{IK4}}

\newcommand*{\Kmn}{\K^{m}_{n}}                                   
\newcommand{\axset}{\mathsf{X}}
\newcommand*{\KSig}{\K_{\axset}}                                   
\newcommand*{\axmn}{\ax4^{m}_{n}}

\newcommand*{\labK}{\lab\Kmn}                                    
\newcommand*{\labS}{\lab\KSig}
\newcommand*{\Rmn}{\rn R^{m}_{n}}                                
\newcommand*{\Rxx}[2]{\rn R^{#1}_{#2}}
\newcommand*{\branchr}{\rn{branch}}                                  
\newcommand*{\intoi}[1]{\into_{#1}}                              
\newcommand*{\Gst}{\sq G^\star}
\newcommand*{\Gsk}{\sq G^\star_k}
\newcommand*{\pth}[1]{\tuple{#1}}                                
\newcommand*{\tcut}[2]{\mathsf{T}_{#1}(\lb{#2})}                 
\newcommand*{\ddesc}{\mathrel{\vartriangleleft}}                

\newcommand*{\lev}[1]{\mathsf{lev}(\lb{#1})}
\newcommand*{\foldof}[1]{\mathsf{fold}(#1)}                       
\newcommand*{\dlt}{\delta}                                       
\newcommand*{\nopp}[1]{\overline{#1}}                            

\title{A Proof Search based Decision Procedure for Pseudo-transitive and Pseudo-dense Modal Logics}
\titlerunning{Deciding Pseudo-transitive and Pseudo-dense Modal Logics}
\author{Lutz Stra\ss burger}{LIX, Ecole Polytechnique, CNRS, Institut Polytechnique Paris, France \and Inria Saclay, France}{}{https://orcid.org/0000-0003-4661-6540}{}
\authorrunning{L.~Stra{\ss}burger}
\Copyright{Lutz Stra{\ss}burger}


\begin{document}

\maketitle

\begin{abstract}
We consider the classical modal logics that are obtained from $\mathsf K$ by adding the axiom saying that $\Box^mA$ implies $\Box^nA$. Such an axiom is called pseudo-transitive for $m<n$, and pseudo-dense for $m>n$. For both cases we present a proof search algorithm using a one-sided labelled sequent calculus. We show that the proof search always terminates, and we either obtain a proof of the given formula or a finite countermodel for it. For the pseudo-transitive logics, the proof search introduces a form of unsound loops that can be wrong. In such a case we eventually get stuck, and learn a small provable sequent that the algorithm has to avoid from then on. By Kruskal's Theorem, this can happen only finitely often. For the pseudo-dense logics, nothing has to be learned, and a bound on the modal depth is enough for termination. We also discuss what happens if several of these axioms are present at the same time.
\end{abstract}

\section{Introduction}
\label{sec:intro}

In this paper, we study the classical modal logics $\Kmn$, which are obtained from $\K$ by adding the axiom
\begin{equation}
  \label{eq:axmn}
  \axmn\colon\quad \fm{\DIA^m\nop A\OR\BOX^n A}
\end{equation}
where $\fm{\BOX^k}$ and $\fm{\DIA^k}$ stand for $k$ boxes and $k$ diamonds, respectively, and $\fm{\nop A}$ is the negation of~$\fm A$. So the axiom says that $\fm{\BOX^mA}$ implies~$\fm{\BOX^nA}$. For $m<n$, the logic $\Kmn$ is called \defn{pseudo-transitive}, and for $m>n$ it is called \defn{pseudo-dense}.
These names come from the property that the binary accessibility relation in the corresponding Kripke semantics has to obey.
The best known examples are transitivity ($m=1$ and $n=2$), density ($m=2$ and $n=1$), and reflexivity ($m=1$ and $n=0$). 

We provide a constructive decision procedure for all these logics. Given a formula, our procedure produces either a proof showing the formula to be valid, or a finite countermodel falsifying the formula.

For  $m,n>1$, it has been a long-standing open problem whether these logics are decidable~\cite{chagrov:zakharyaschev:97}. In fact, in~\cite{wolter:zakharyaschev:07} it was listed as \emph{``perhaps one of the most intriguing open problems in modal logic.''}

The cases for $m=1$ and the cases for $n=1$ have been solved by Gabbay~\cite{gabbay:72}. For the pseudo-dense logics, a proof for decidability has been given by Lyon and Ostropolski-Nalewaja~\cite{lyon:ostropolski:24}, but as already observed by Knudstorp~\cite{knudstorp:26}, this proof has some gaps. %
Knudstorp~\cite{knudstorp:26} also proves the finite model property for pseudo-dense logics. At the time of this writing, an AI-generated proof of the finite model property (and decidability) of pseudo-transitive logics has been made public in~\cite{jiewertz:26}. 

However, the proofs in~\cite{gabbay:72,knudstorp:26,jiewertz:26} are model-theoretic, and they do not tell us how to find a proof or a countermodel, except by enumerating all proofs and all finite models.

On the other hand, there are several cut-free proof systems for these logics: labelled sequent calculi~\cite{negri:2005,ramanayake:18}, nested sequent calculi~\cite{marin:str:tacl15}, and indexed nested calculi~\cite{fitting:15,marin:str:17}. But these systems do not immediately give a decision procedure. Ramanayake~\cite[Section~7]{ramanayake:18} mentions two problems that are left open: when can we stop the proof search, and how do we get a countermodel from it? In this paper, we give an answer to both questions for the logics~$\Kmn$.

Our procedure is based on a labelled proof system. We could equally well have used nested sequents (in particular, since the search explicitly only looks at
\emph{''tree-like''} sequents), but we think that the description of the algorithm and the arguments for showing termination and completeness are less cumbersome with explicit labels around. The main idea is the same as the one recently employed for showing decidability for the intuitionistic modal logics $\ISfour$ and $\IKfour$ in~\cite{girlando:etal:26}.\footnote{But since our logics are classical, the whole presentation is much simpler than in~\cite{girlando:etal:26}.}

Obviously, the main difficulty for our work here is the axiom~\eqref{eq:axmn}. It says that for every path of length $n$ there is a path of length $m$ with the same endpoints, and this destroys the tree structure of the sequents. To overcome this we use three main ingredients. First, we introduce \emph{macro-rules} that keep the tree structure. Instead of adding a path between two labels, they add a new branch with a copy of the second label and all its descendants. Second, we use \emph{loops}, so that the sequents cannot grow forever. Such a loop is only a guess, and it can be wrong. And third, whenever the search gets stuck because of a wrong loop, then we \emph{learn} a small provable sequent that has to be avoided from then on. 

\subparagraph*{Organisation.} In \Cref{sec:prelims} we recall the logics $\Kmn$, introduce the labelled proof systems~$\labK$, and show cut elimination for them. The next four sections are about the pseudo-transitive logics. In \Cref{sec:search} we give all details of the proof search algorithm. In \Cref{sec:termination} we show that it always terminates. In \Cref{sec:completeness} we show its completeness, by retrieving a countermodel from the sequent at which the search ends, and in \Cref{sec:soundness} we show its soundness, i.e., that everything that is learned is provable. The pseudo-dense logics are simpler, and \Cref{sec:dense} contains the algorithm and all proofs for them. Finally, in \Cref{sec:sets} we discuss sets of axioms.

\subparagraph*{Usage of AI.}
I originally planned to write this paper without AI, as I had a proof for $\K^2_3$ and for the pseudo-dense case. But after the appearance of~\cite{jiewertz:26}, I decided to speed up the process by using Claude Opus 5.5 to (i) search the literature, (ii) formalize my proofs in Rocq\footnote{The Rocq formalization can be found here: \url{https://github.com/ls2/Kmn-Rocq}.} and correct small mistakes in the process, (iii) extend them to the general case, and (iv) simplify and unify the argument, as the two cases were rather different before.\footnote{I additionally used Claude to produce an implementation of the decision procedure in Ocaml, that can also be run in the web browser:\\ %
\url{https://www.lix.polytechnique.fr/Labo/Lutz.Strassburger/Software/KMN/Kmn-page.html}.}

The writing of the text itself is a mixture of my own and Claude's. As this is the first paper that I am writing with the help of AI, I am---like the whole community---still in the process of figuring out how to deal with this. My experience with this paper is that in some aspects Claude's output is very good (all figures and examples are from Claude), but in some aspects it is very bad (I had to rewrite most of Claude's definitions, and some of the proofs). Most of the prose in between definitions and lemmas has been written by myself. Overall, I hope to have used the best of both worlds and produced something that is easily accessible to the human reader.

\section{Preliminaries}
\label{sec:prelims}

\subsection{The Logics}
\label{sec:logics}

Formulas are denoted by capital letters~$\fm A$, $\fm B$, $\fm C$,~\ldots\ and are constructed from a countable set~$\Atms$ of \emph{atomic propositions} (denoted by lowercase~$\fm a$, $\fm b$, $\fm c$,~\ldots) and their negations $\fm{\nop a}$, $\fm{\nop b}$, $\fm{\nop c}$,~\ldots\ as
\[
\fm A \coloncolonequals \fm a \mid \fm{\nop a} \mid \fm{(A \AND A)} \mid \fm{(A \OR A)} \mid \fm{\BOX A} \mid \fm{\DIA A}
\]
The \defn{negation} $\fm{\nop A}$ of an arbitrary formula~$\fm A$ can be defined via the de Morgan laws:
\[
\fm{\nop{\nop a}}=\fm a
\qquad
\fm{\nopp{A\AND B}}=\fm{\nop A\OR\nop B}
\qquad
\fm{\nopp{A\OR B}}=\fm{\nop A\AND\nop B}
\qquad
\fm{\nopp{\BOX A}}=\fm{\DIA\nop A}
\qquad
\fm{\nopp{\DIA A}}=\fm{\BOX\nop A}
\]
It immediately follows that $\fm{\nop{\nop A}}=\fm A$ for all formulas~$\fm A$. For $m,n\ge0$, the logic~$\Kmn$ is obtained from the classical modal logic $\K$ by adding the axiom $\axmn$ in~\eqref{eq:axmn}.

\begin{definition}[Frame, model]\label{def:model}
A \defn{frame} is a pair $\F=\tuple{W,\rel}$ of a nonempty set~$W$ of \defn{worlds} and an \defn{accessibility relation} $\rel\subseteq W\times W$. A \defn{path} of length $k\ge0$ from $\lb x$ to $\lb y$ is a sequence $\pth{\lb{x_0},\ldots,\lb{x_k}}$ of worlds with $\lb{x_0}=\lb x$ and $\lb{x_k}=\lb y$ and $\accs{x_i}{x_{i+1}}$ for all $i<k$. We say that $\F$ is a \defn{$\Kmn$-frame} if{f} whenever there is a path of length $n$ from $\lb x$ to $\lb y$, then there is also a path of length $m$ from $\lb x$ to~$\lb y$. A \defn{model} $\M=\tuple{W,\rel,V}$ is a frame together with a \defn{valuation function} $V\colon W\to2^{\Atms}$. A \defn{$\Kmn$-model} is a model whose frame is a $\Kmn$-frame. The \defn{forcing relation}~$\Vdash$ between worlds $\lb w$ of a model $\M$ and formulas is defined inductively as follows:
\[
\begin{array}{l@{\quad\mbox{if{f}}\quad}l}
\force\M wa & \fm a\in V(\lb w)\\
\force\M w{\nop a} & \fm a\notin V(\lb w)\\
\force\M w{A\AND B} & \force\M wA\mbox{ and }\force\M wB\\
\force\M w{A\OR B} & \force\M wA\mbox{ or }\force\M wB\\
\force\M w{\BOX A} & \force\M uA\mbox{ for all worlds $\lb u$ with $\accs wu$}\\
\force\M w{\DIA A} & \force\M uA\mbox{ for some world $\lb u$ with $\accs wu$}
\end{array}
\]
If $\force\M wA$, then we say that $\fm A$ is \defn{true} at~$\lb w$. Otherwise we write $\nforce\M wA$, and say that $\fm A$ is \defn{false} at~$\lb w$. By a straightforward induction on~$\fm A$, we have $\force\M w{\nop A}$ if and only if $\nforce\M wA$.
\end{definition}

\begin{theorem}[Completeness, see, e.g.,~\cite{chagrov:zakharyaschev:97}]\label{thm:kripke}
A formula is a theorem of\/ $\Kmn$ if and only if it is true at all worlds of all $\Kmn$-models.
\end{theorem}

For $m=n$, we have $\Kmn=\K$. So from now on, we assume $m\ne n$. In \Crefrange{sec:search}{sec:soundness}, we have $1\le m<n$, and in \Cref{sec:dense}, we have $m>n\ge0$. The remaining case is trivial:

\begin{remark}[The case $m=0<n$]\label{rem:mzero}
  Here every path of length $n$ is a cycle. So if there is a path $\pth{\lb{x_0},\ldots,\lb{x_n}}$ with $\lb{x_0}=\lb r$, then $\lb{x_n}=\lb r$, and $\lb{x_1}$ is the only world $\lb y$ with $\accs ry$, because $\pth{\lb{x_1},\ldots,\lb{x_n},\lb y}$ is also a path of length~$n$. The same holds for the other worlds on this path. So the part of the model that can be reached from $\lb r$ is either a single cycle whose length divides~$n$, or it does not contain any path of length~$n$.
  Now observe that the formula $\fm{\DIA^n(a\OR\nop a)}$ is true at $\lb r$ if and only if there is a path of length $n$ that starts at~$\lb r$. Thus we have that $\fm F$ is true at $\lb r$ in all models of this kind if and only if $\fm{\DIA^n(a\OR\nop a)\OR F}$ is a theorem of~$\K$.
  Hence, $\fm F$ is a theorem of $\Kmn$ if and only if $\fm F$ is true in all models that consist of one cycle of length~$n$, and $\fm{\DIA^n(a\OR\nop a)\OR F}$ is a theorem of~$\K$. And both conditions are decidable.
\end{remark}

\subsection{The Proof System}
\label{sec:proof:system}

We assume a countable set of \defn{labels}, denoted by $\lb x$, $\lb y$, $\lb z$, \emph{etc.} A \defn{relational atom} is an expression $\accs xy$, and a \defn{labelled formula} is a pair $\labels xA$ of a label $\lb x$ and a formula~$\fm A$. A (one-sided labelled) \defn{sequent} $\sq G$ is a finite set of relational atoms and labelled formulas. Its meaning is that at least one of its labelled formulas is true, whenever all its relational atoms hold. We write $\sq G,\sq H$ for $\sq G\cup\sq H$, and $\labelsof G$ for the set of labels occurring in~$\sq G$. If $\labels xA\in\sq G$, then we also say that $\fm A$ is \emph{at}~$\lb x$. Paths in $\sq G$ are defined in the same way as in \Cref{def:model}, using the relational atoms of~$\sq G$.

\begin{figure}[!t]
\def\myskip{3.2ex}
\centering
\begin{tabular}{c@{\qquad\qquad}c}
\multicolumn{2}{c}{$\vlinf{\axr}{}{\sq G,\labels xa,\labels x{\nop a}}{}$}\\[\myskip]
$\vliinf{\AND}{}{\sq G,\labels x{A\AND B}}{\sq G,\labels x{A\AND B},\labels xA}{\sq G,\labels x{A\AND B},\labels xB}$ &
$\vlinf{\OR}{}{\sq G,\labels x{A\OR B}}{\sq G,\labels x{A\OR B},\labels xA,\labels xB}$\\[\myskip]
$\vlinf{\BOX}{\proviso{$\lb y$ fresh}}{\sq G,\labels x{\BOX A}}{\sq G,\accs xy,\labels x{\BOX A},\labels yA}$ &
$\vlinf{\DIA}{}{\sq G,\accs xy,\labels x{\DIA A}}{\sq G,\accs xy,\labels x{\DIA A},\labels yA}$\\[2ex]
\multicolumn{2}{c}{\hbox to .93\linewidth{\dotfill}}\\[1.5ex]
\multicolumn{2}{c}{$\vlinf{\Rmn}{\proviso{$\lb{v_0}=\lb{x_0}$, $\lb{v_m}=\lb{x_n}$, and $\lb{v_1},\ldots,\lb{v_{m-1}}$ fresh}}{\sq G,\accs{x_0}{x_1},\ldots,\accs{x_{n-1}}{x_n}}{\sq G,\accs{x_0}{x_1},\ldots,\accs{x_{n-1}}{x_n},\accs{v_0}{v_1},\ldots,\accs{v_{m-1}}{v_m}}$}\\[1ex]
\end{tabular}
\caption{System $\labK$}
\label{fig:labK}
\end{figure}

System $\labK$ is shown in \Cref{fig:labK}, where we assume $m\ge1$ (see \Cref{rem:mzero}). The \defn{logical rules} above the dotted line are the standard labelled rules for $\K$ (see, e.g.,~\cite{negri:2005}), written in a one-sided way. Below the dotted line there is one \defn{structural rule}~$\Rmn$, which is the direct translation of the frame condition: if there is a path of length $n$, then we add a path of length $m$ with the same endpoints. For $n=0$, the rule can be applied to every label $\lb{x_0}\in\labelsof G$, and it adds a cycle of length~$m$. All rules are cumulative, i.e., every premise contains the conclusion. \emph{Derivations} and \emph{proofs} are defined as usual, where each leaf of a proof is the conclusion of an~$\axr$-rule instance.

\begin{lemma}\label{lem:subst}
Let $\sigma$ be a map from labels to labels, and let $\sq G\sigma$ be the result of replacing each label $\lb x$ in $\sq G$ by~$\sigma(\lb x)$. If $\sq G$ has a proof of height~$h$ in $\labK$ and $\sq G\sigma\subseteq\sq H$, then $\sq H$ has a proof of height at most~$h$ in~$\labK$.
\end{lemma}

\begin{proof}
By induction on~$h$. If $\sq G$ is the conclusion of~$\axr$, then so is~$\sq H$. Otherwise, let $\sq G,\sq D_1,\ldots,\sq G,\sq D_k$ be the premises of the last rule in the proof of~$\sq G$. We can extend $\sigma$ to the fresh labels, such that they are mapped to labels that are fresh for~$\sq H$. By induction hypothesis, $\sq H,\sq D_i\sigma$ is provable for all~$i$, and we can apply the same rule to~$\sq H$.
\end{proof}

In particular, weakening is admissible and does not increase the height of the proof.

\begin{lemma}\label{lem:genid}
Every sequent of shape $\sq G,\labels xA,\labels x{\nop A}$ is provable in~$\labK$.
\end{lemma}

\begin{proof}
By induction on~$\fm A$. For atoms we use~$\axr$. For $\fm{B\AND C}$ and $\fm{\nop B\OR\nop C}$ we apply $\OR$ and then~$\AND$, and for $\fm{\BOX B}$ and $\fm{\DIA\nop B}$ we apply $\BOX$ and then~$\DIA$. In all cases, the premises are provable by induction hypothesis.
\end{proof}

Maybe one of the most surprising facts about our algorithm is that we use the $\cutr$-rule in our proof search. The following theorem says that it can be eliminated from a proof.
To make the paper self-contained, we give a syntactic cut elimination proof, which mostly follows the one by Negri~\cite[Theorem~4.13]{negri:2005}. The rule $\Rmn$ does not cause any problems, because it is a geometric rule in the sense of~\cite{negri:2003}. Since our sequents are sets and all our rules are cumulative, we do not need separate arguments for contraction and for the invertibility of the rules.

\begin{theorem}[Cut elimination]\label{thm:cut}
The rule
\begin{equation}
  \label{eq:cut}
  \vliinf{\cutr}{\proviso{$\lb x\in\labelsof G$}}{\sq G}{\sq G,\labels xA}{\sq G,\labels x{\nop A}}
\end{equation}
is admissible in $\labK$.
\end{theorem}

\begin{proof}
Let $\pi_1$ and $\pi_2$ be proofs in $\labK$ of $\sq G,\labels xA$ and $\sq G,\labels x{\nop A}$, respectively. We show that $\sq G$ is provable in~$\labK$, by induction on the size of~$\fm A$ (i.e., the number of symbols $\AND,\OR,\BOX,\DIA$ in~$\fm A$, which is the same for~$\fm{\nop A}$), with a subinduction on the sum of the heights of $\pi_1$ and~$\pi_2$. The two premises are symmetric, because $\fm{\nop{\nop A}}=\fm A$. If $\labels xA\in\sq G$ or $\labels x{\nop A}\in\sq G$, then $\pi_1$ or $\pi_2$ is already a proof of~$\sq G$. So we assume that this is not the case.
\begin{enumerate}[(1)]
\item \emph{One of the two proofs, say~$\pi_1$, consists only of~$\axr$.} Then there are $\labels ya$ and $\labels y{\nop a}$ in $\sq G,\labels xA$. None of them can be~$\labels xA$, because then the other one would be $\labels x{\nop A}\in\sq G$. So $\sq G$ is also the conclusion of~$\axr$.
\item\label[case]{c:perm} \emph{In one of the two proofs, say~$\pi_1$, the formula $\labels xA$ is not principal in the last rule~$\rn r$.} In particular, this is the case if $\rn r$ is the rule~$\Rmn$. Then the premises of $\rn r$ are $\sq G_i,\labels xA$ for some $\sq G_i\supseteq\sq G$, and we can also apply $\rn r$ to~$\sq G$, with the premises~$\sq G_i$. (For $\Rmn$ with $n=0$ we need here that $\lb x\in\labelsof G$.) By \Cref{lem:subst}, $\sq G_i,\labels x{\nop A}$ has a proof whose height is at most the height of~$\pi_2$. So by the subinduction hypothesis all $\sq G_i$ are provable, and hence $\sq G$ is provable.
\item \emph{In both proofs, the cut formula is principal in the last rule.} Then we use the same argument as in \Cref{c:perm} to remove the cut formula from the premises of these two rules, and after that, we use cuts on smaller formulas. Because of the symmetry, there are only two cases:
\begin{itemize}
\item $\fm A=\fm{B\AND C}$ and $\fm{\nop A}=\fm{\nop B\OR\nop C}$. The premises of the last rules in $\pi_1$ and $\pi_2$ are
\[
\sq G,\labels xA,\labels xB
\qquad\quad
\sq G,\labels xA,\labels xC
\qquad\quad
\sq G,\labels x{\nop A},\labels x{\nop B},\labels x{\nop C}
\]
By \Cref{lem:subst}, we have that $\sq G,\labels x{\nop A},\labels xB$ has a proof whose height is at most the height of~$\pi_2$. So by the subinduction hypothesis, also $\sq G,\labels xB$ is provable. In the same way we get that $\sq G,\labels xC$ and $\sq G,\labels x{\nop B},\labels x{\nop C}$ are provable. By induction hypothesis for $\fm B$ (and weakening), we have that $\sq G,\labels x{\nop C}$ is provable, and by induction hypothesis for~$\fm C$, also $\sq G$ is provable.
\item $\fm A=\fm{\BOX B}$ and $\fm{\nop A}=\fm{\DIA\nop B}$. The premises of the last rules in $\pi_1$ and $\pi_2$ are
\[
\sq G,\accs xy,\labels xA,\labels yB
\qquad\quad
\sq G,\labels x{\nop A},\labels z{\nop B}
\]
where $\lb y$ is fresh and $\accs xz\in\sq G$. As before, we get from the subinduction hypothesis that $\sq G,\accs xy,\labels yB$ and $\sq G,\labels z{\nop B}$ are provable. If we replace $\lb y$ by $\lb z$ in the first of these two sequents, we get $\sq G,\labels zB$, which is provable by \Cref{lem:subst}. By induction hypothesis for~$\fm B$, we have that $\sq G$ is provable.\qedhere
\end{itemize}
\end{enumerate}
\end{proof}

\begin{theorem}[Soundness and completeness of $\labK$]\label{thm:labK}
The sequent $\labels rF$ is provable in $\labK$ if and only if $\fm F$ is a theorem of~$\Kmn$.
\end{theorem}

\begin{proof}
We say that a sequent $\sq G$ is \emph{valid} if{f} for every $\Kmn$-model $\M$ and every map $\varphi$ from $\labelsof G$ to the worlds of $\M$, such that $\varphi(\lb x)\rel\varphi(\lb y)$ for all $\accs xy\in\sq G$, there is a labelled formula $\labels xA\in\sq G$ with $\M,\varphi(\lb x)\Vdash\fm A$. If the premises of a rule in $\labK$ are valid, then so is its conclusion. For $\Rmn$ this holds because we only consider $\Kmn$-models. And for all other rules it can be shown by contradiction: from a countermodel of the conclusion, we can construct a countermodel of one of the premises. Hence, whenever $\labels rF$ is provable in $\labK$, then $\fm F$ is valid, and therefore $\fm F$ is a theorem of  $\Kmn$ by \Cref{thm:kripke}.

Conversely, assume $\fm F$ is a theorem of  $\Kmn$. Then it is derivable from the axioms of $\Kmn$ via modus ponens and necessitation. For propositional tautologies and for the axiom $\fm{\DIA(A\AND\nop B)\OR(\DIA\nop A\OR\BOX B)}$ of~$\K$ it is straightforward to find a proof. For the axiom~\eqref{eq:axmn}, we apply $\OR$ once, $\BOX$ exactly $n$ times, then~$\Rmn$, and $\DIA$ exactly $m$ times, and conclude by \Cref{lem:genid}. An example is shown in \Cref{fig:proof} in \Cref{sec:ex}. For necessitation, let $\labels yA$ be provable. Then $\accs ry,\labels r{\BOX A},\labels yA$ is provable by weakening, and $\labels r{\BOX A}$ follows by~$\BOX$. Finally, for modus ponens, let $\labels rA$ and $\labels r{\nop A\OR B}$ be provable. By $\AND$ and \Cref{lem:genid}, $\labels r{\nop A},\labels rB,\labels r{A\AND\nop B}$ is provable. So with a cut on $\fm{\nop A\OR B}$ we get $\labels r{\nop A},\labels rB$, and with a cut on $\fm A$ we get~$\labels rB$. These cuts can be eliminated by \Cref{thm:cut}.
\end{proof}

\subsection{Models from Sequents}
\label{sec:models}

A labelled sequent contains sufficient information to extract a model. Since we want to have a countermodel, the formulas in the sequent should be false in this model.

\begin{definition}[Model of a sequent]\label{def:modelofsequent}
Let $\sq G$ be a sequent. We write $\accsq xy$ if{f} $\accs xy\in\sq G$. The \defn{model $\modelof G$ of}~$\sq G$ is the triple $\modelof G=\tuple{\labelsof G,\grel G,V}$, where $\fm a\in V(\lb x)$ if{f} $\labels x{\nop a}\in\sq G$.
\end{definition}

\begin{definition}[Happy labelled formula, happy sequent]\label{def:happy}
Let $\sq G$ be a sequent. A labelled formula in $\sq G$ is \defn{happy} if{f} the following conditions hold:
\begin{itemize}[noitemsep]
\item $\labels xa$ is happy if{f}\/ $\labels x{\nop a}\notin\sq G$, and $\labels x{\nop a}$ is happy if{f}\/ $\labels xa\notin\sq G$;
\item $\labels x{A\AND B}$ is happy if{f}\/ $\labels xA\in\sq G$ or $\labels xB\in\sq G$;
\item $\labels x{A\OR B}$ is happy if{f}\/ $\labels xA\in\sq G$ and $\labels xB\in\sq G$;
\item $\labels x{\BOX A}$ is happy if{f}\/ $\labels yA\in\sq G$ for some $\lb y$ with $\accsq xy$;
\item $\labels x{\DIA A}$ is happy if{f}\/ $\labels yA\in\sq G$ for all $\lb y$ with $\accsq xy$.
\end{itemize}
Otherwise it is \defn{unhappy}. A path $\pth{\lb{x_0},\ldots,\lb{x_n}}$ of length $n$ in $\sq G$ is \defn{happy} if{f} there is a path of length~$m$ from $\lb{x_0}$ to $\lb{x_n}$ in~$\sq G$. The sequent $\sq G$ is \defn{happy} if{f} all its labelled formulas and all its paths of length~$n$ are happy.
\end{definition}

\begin{theorem}\label{thm:happy}
For a happy sequent~$\sq G$, its model $\modelof G$ is a $\Kmn$-model, and we have $\nforce{\modelof G}xA$ for all $\labels xA\in\sq G$.
\end{theorem}

\begin{proof}
It is a $\Kmn$-model because all paths of length $n$ are happy. The rest is a straightforward induction on the structure of $\fm A$.
\end{proof}

\begin{definition}[Axiomatic sequent]\label{def:axiomatic}
A sequent $\sq G$ is \defn{axiomatic} if{f} there are a label $\lb x$ and a formula $\fm A$ such that $\labels xA\in\sq G$ and $\labels x{\nop A}\in\sq G$.
\end{definition}

By \Cref{lem:genid}, every axiomatic sequent is provable in~$\labK$.

\section{Proof Search for Pseudo-Transitive Logics}
\label{sec:search}

In this section and the following three sections, we fix natural numbers $m$ and $n$ with $1\le m<n$, and we fix a formula~$\fm F$. For arbitrary natural numbers $i$ and $j$, we write $i\equiv j$ if{f} $i$ and $j$ are congruent modulo~$n-m$. If $n=m+1$, for example for the logic~$\K^2_3$, then we always have $i\equiv j$, and everything that we say about $\equiv$ can be ignored.

The proof search for $\fm F$ (which is at the same time a countermodel search) starts with $\labels rF$ and extends one sequent $\sq G$ step by step. This sequent is always a tree. In order to get a finite countermodel, we add loops to it. If this makes everybody happy, then we are done. If the search gets stuck, then we learn a small provable sequent, undo the last steps, and continue. The learned sequents tell the search what it has to avoid. They also control the loops. If $\labels rF$ itself has to be avoided, then $\fm F$ is provable.

\begin{definition}[Nice sequent]\label{def:nice}
A formula $\fm A$ is \defn{relevant} if{f} one of $\fm A$ or $\fm{\nop A}$ is a subformula of~$\fm F$. A sequent $\sq G$ is \defn{nice} if{f} all its formulas are relevant, and its labels form a finite tree with respect to~$\grel G$. If $\accsq xy$, then $\lb y$ is a \defn{child} of~$\lb x$. If there is a path of length $k$ from $\lb x$ to~$\lb y$, then we say that $\lb y$ is a \defn{descendant} of~$\lb x$, at \defn{distance}~$k$, and that $\lb x$ is an \defn{ancestor} of~$\lb y$. If $k\ge1$, then $\lb y$ is a \defn{proper descendant} of~$\lb x$. The \defn{tree of $\lb x$}, denoted by~$\treeofy x$, is the part of $\sq G$ that consists of all descendants of~$\lb x$, including $\lb x$ itself. We write $\treeofp x$ for the part that consists of the proper descendants of~$\lb x$.
\end{definition}

There are only finitely many relevant formulas, and if $\fm A$ is relevant, then so are $\fm{\nop A}$ and all subformulas of~$\fm A$.

\subsection{Semi-Saturation}
\label{sec:semisat}

First we apply all rules that do not need new labels, i.e., all logical rules except for~$\BOX$. We also use $\cutr$, but only on relevant formulas.

\begin{definition}[Semi-saturation]\label{def:semisat}
  A nice sequent $\sq G$ is \defn{semi-saturated} if{f} for every label $\lb x\in\labelsof G$ and every relevant formula $\fm A$ we have $\labels xA\in\sq G$ or $\labels x{\nop A}\in\sq G$, and all labelled formulas in $\sq G$ are happy, except some formulas of shape $\fm a$, $\fm{\nop a}$, and~$\fm{\BOX A}$.
  A \defn{semi-saturation tree} for $\sq G$ is a derivation tree with conclusion $\sq G$ that is constructed by applying the rules in $\set{\AND,\OR,\DIA,\cutr}$, where $\cutr$ is only applied to relevant formulas, no rule is applied to an axiomatic sequent, and no premise of a rule instance is equal to its conclusion.
  If every leaf of a semi-saturation tree is semi-saturated or axiomatic, then we write
\begin{equation}
  \label{eq:ssatr}
  \vliiinf{\ssatr}{}{\sq G}{\sq G_1}{\ldots}{\sq G_k}
\end{equation}
where $\sq G_1,\ldots,\sq G_k$ are these leaves, and call the set $\set{\sq G_1,\ldots,\sq G_k}$ a \defn{semi-saturation} of~$\sq G$.
\end{definition}

Every nice sequent has a semi-saturation, because no new labels are created, and so only finitely many formulas can be added. If all premises of $\ssatr$ are provable in $\labK$, then so is its conclusion, by \Cref{thm:cut}. All premises of $\ssatr$ are nice, and they have the same labels and the same relational atoms as the conclusion. The next lemma says that the semi-saturation contains everything that we could want.

\begin{lemma}\label{lem:minimal}
Let $\sq G$ and $\sq H$ be nice sequents with the same labels and the same relational atoms, and let $\sq G\subseteq\sq H$. If $\sq H$ is semi-saturated and not axiomatic, then $\sq H$ is in every semi-saturation of~$\sq G$.
\end{lemma}

\begin{proof}
  Here we make crucial use of the fact that for every $\lb x$ and every relevant formula $\fm A$, we have one of $\labels xA\in\sq H$ or $\labels x{\nop A}\in\sq H$. Now we
 go from the root of the semi-saturation tree for $\sq G$ to a leaf, and always choose a premise that is contained in~$\sq H$. For $\cutr$ there is one, because $\sq H$ contains $\labels xA$ or $\labels x{\nop A}$. For the other rules there is one because the principal formula is in $\sq H$, and it is happy in~$\sq H$. So we end at a leaf $\sq G'\subseteq\sq H$, which is not axiomatic, and hence semi-saturated. For every $\lb x$ and every relevant $\fm A$, it contains $\labels xA$ or $\labels x{\nop A}$, and $\sq H$ does not contain both. So $\sq G'=\sq H$.
\end{proof}

\subsection{Branching Rule and Premise Sequents}
\label{sec:macro}

\begin{figure}[!t]
\centering
\begin{tikzpicture}[scale=.95]
\begin{scope}
\node[nd] (r) at (0,-.95) {$\lb r$};
\node[nd] (0) at (0,0) {$\lb{x_0}$}; \node[nd] (1) at (0,.95) {$\lb{x_1}$}; \node[nd] (2) at (0,1.9) {$\lb{x_2}$};
\draw[semithick,fill=black!7] (0,2.85)--(-.5,3.75)--(.5,3.75)--cycle;
\node[nd] (3) at (0,2.85) {$\lb{x_3}$};
\foreach \a/\b in {r/0,0/1,1/2,2/3} \draw[Rr] (\a)--(\b);
\node[fm,anchor=west] at (.5,3.4) {$\treeofy{x_3}$};
\node[st] at (0,-1.65) {$\sq G$};
\end{scope}
\begin{scope}[xshift=4.3cm]
\node[nd] (r) at (0,-.95) {$\lb r$};
\node[nd] (0) at (0,0) {$\lb{x_0}$}; \node[nd] (1) at (-.7,.95) {$\lb{x_1}$}; \node[nd] (2) at (-.7,1.9) {$\lb{x_2}$};
\draw[semithick,fill=black!7] (-.7,2.85)--(-1.2,3.75)--(-.2,3.75)--cycle;
\node[nd] (3) at (-.7,2.85) {$\lb{x_3}$};
\node[nd] (v) at (.8,.95) {$\lb{v_1}$};
\draw[semithick,fill=black!7] (.8,1.9)--(.3,2.8)--(1.3,2.8)--cycle;
\node[nd] (z) at (.8,1.9) {$\lb z$};
\foreach \a/\b in {r/0,0/1,1/2,2/3,0/v,v/z} \draw[Rr] (\a)--(\b);
\node[fm,anchor=west] at (1.3,2.45) {copy of $\treeofy{x_3}$};
\node[st] at (0,-1.65) {premise of $\branchr$};
\end{scope}
\begin{scope}[xshift=9.6cm]
\node[nd] (r) at (0,-.95) {$\lb r$};
\node[nd] (0) at (0,0) {$\lb{x_0}$}; \node[nd] (1) at (-.7,.95) {$\lb{x_1}$}; \node[nd] (2) at (-.7,1.9) {$\lb{x_2}$};
\draw[semithick,fill=black!7] (-.7,2.85)--(-1.2,3.75)--(-.2,3.75)--cycle;
\node[nd] (3) at (-.7,2.85) {$\lb{x_3}$};
\node[nd] (v) at (.8,1.42) {$\lb{v_1}$};
\foreach \a/\b in {r/0,0/1,1/2,2/3,0/v,v/3} \draw[Rr] (\a)--(\b);
\node[st] at (0,-1.65) {premise of $\Rxx23$};
\end{scope}
\end{tikzpicture}
\caption{The macro-rule $\branchr$ for $m=2$ and $n=3$, compared to the rule $\Rxx23$.}
\label{fig:pathr}
\end{figure}
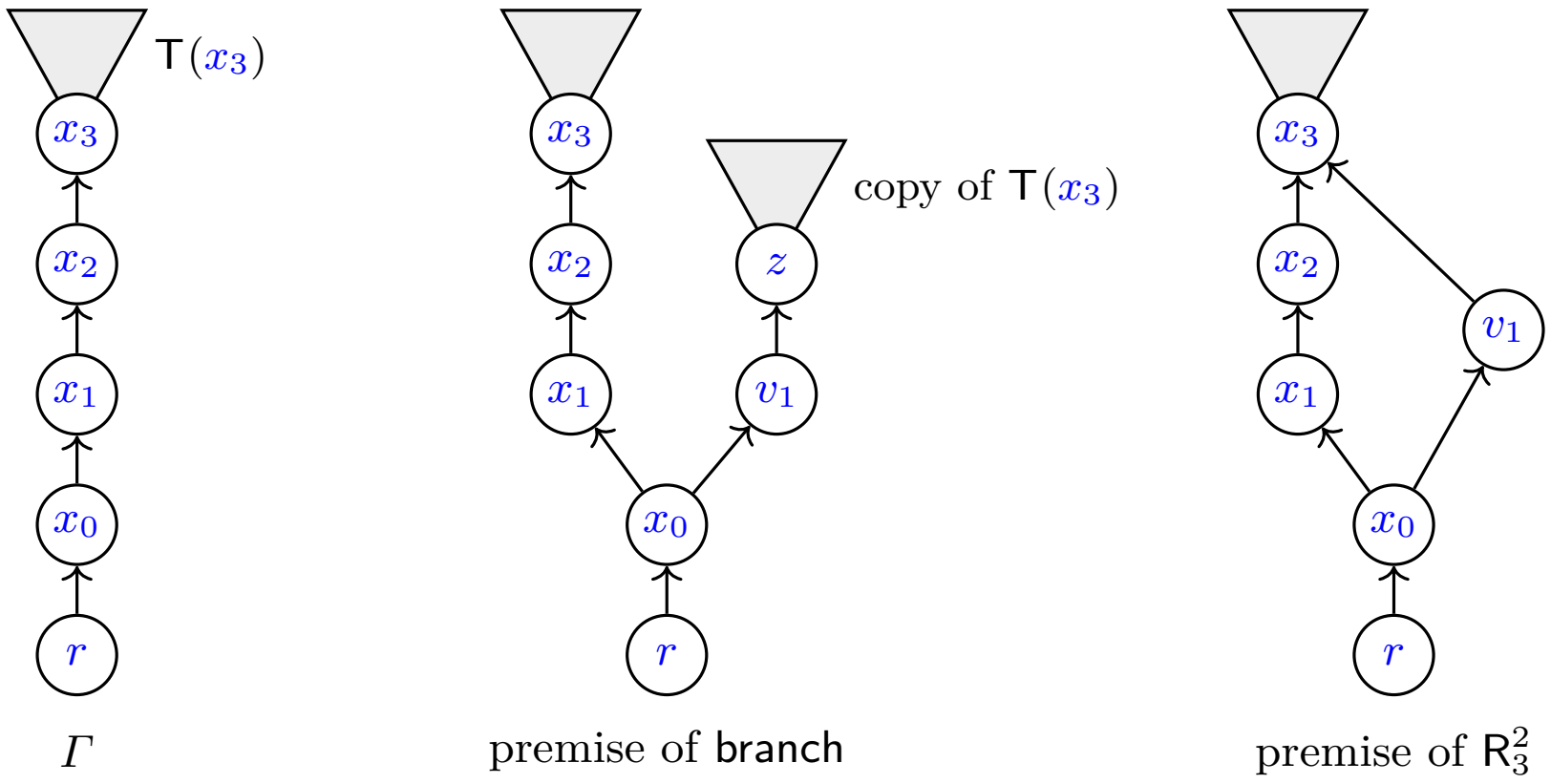

In a semi-saturated sequent that is not axiomatic, there are only two reasons for not being happy: a formula $\labels x{\BOX A}$ needs a new label, or a path $\pth{\lb{x_0},\ldots,\lb{x_n}}$ needs a new path of length $m$ from $\lb{x_0}$ to~$\lb{x_n}$. In the first case, we apply the rule~$\BOX$, and the sequent remains a tree. In the second case, we could apply the rule~$\Rmn$, but then the sequent would not be a tree any more. Therefore, we use the following branching rule, which does not lead to $\lb{x_n}$ itself, but to a copy of it:
\begin{equation}
  \label{eq:pathr}
  \vlinf{\branchr}{\proviso{\shortstack[l]{$\lb{v_0}=\lb{x_0}$, and $\lb{v_1},\ldots,\lb{v_{m-1}}$ fresh,\\and $\treeofy z$ a fresh copy of $\treeofy{x_n}$}}}{\sq G,\accs{x_0}{x_1},\ldots,\accs{x_{n-1}}{x_n}}{\sq G,\accs{x_0}{x_1},\ldots,\accs{x_{n-1}}{x_n},\accs{v_0}{v_1},\ldots,\accs{v_{m-1}}z,\treeofy z}
\end{equation}
Here, $\treeofy z$ being a \emph{fresh copy} means that all labels of $\treeofy{x_n}$ are replaced by fresh ones, and $\lb z$ is the copy of~$\lb{x_n}$. For $m=1$, the only new atoms are $\accs{x_0}z$ and those in~$\treeofy z$. See \Cref{fig:pathr} for an example.

We call the formulas $\labels x{\BOX A}$, and the pairs $(\lb{x_0},\lb{x_n})$ for which we want a path of length $m$ from $\lb{x_0}$ to~$\lb{x_n}$, the \emph{demands} of the search. The exact definition will be given in \Cref{sec:demands}, since it depends on the loops.

\begin{definition}[Premise sequents]\label{def:premise}
Let $\sq G$ be a nice sequent. We define a nice sequent~$\sq G^+$ and a set of \defn{new labels}:
\begin{itemize}
\item For a formula $\labels x{\BOX A}\in\sq G$ let $\sq G^+=\sq G,\accs xy,\labels yA$. The only new label is~$\lb y$, which is fresh.
\item For a pair $(\lb{x_0},\lb{x_n})$ of labels of $\sq G$ let
\begin{equation}
  \label{eq:gplus}
  \sq G^+=\sq G,\accs{v_0}{v_1},\ldots,\accs{v_{m-1}}z,\treeofy z
\end{equation}
where $\lb{v_0},\ldots,\lb{v_{m-1}}$ and $\treeofy z$ are as in the rule $\branchr$ in~\eqref{eq:pathr}. The new labels are $\lb{v_1},\ldots,\lb{v_{m-1}}$ and~$\lb z$.
\end{itemize}
If $\sq G$ is semi-saturated and not axiomatic, then the \defn{premise sequents} of $\sq G$ at $\labels x{\BOX A}$ or at $(\lb{x_0},\lb{x_n})$, respectively, are the premises $\sq G_1,\ldots,\sq G_k$ of an instance of~\eqref{eq:ssatr}:
\[
\vliiinf{\ssatr}{}{\sq G^+}{\sq G_1}{\ldots}{\sq G_k}
\]
\end{definition}

In this definition, the sequent $\sq G^+$ is either the premise of a $\BOX$-rule or the premise of a $\branchr$-rule. And in the semi-saturation tree for $\sq G^+$, formulas are only added at new labels: at the labels of $\sq G$ and at their copies, there is already $\fm A$ or $\fm{\nop A}$ for every relevant formula~$\fm A$, and all formulas are happy, except some of shape $\fm a$, $\fm{\nop a}$, and~$\fm{\BOX A}$. So if a rule added its formulas at one of these labels, then one of its premises would be equal to its conclusion.

\begin{lemma}\label{lem:premise}
Let $\sq G$ be nice, semi-saturated, and not axiomatic, and let $\sq H$ be a premise sequent of $\sq G$ that is not axiomatic. Then $\sq H$ is semi-saturated, and $\sq H$ and $\sq G$ have the same formulas at all labels of~$\sq G$. If $\sq G^+$ is as in~\eqref{eq:gplus}, then $\lb z$ and $\lb{x_n}$ have the same formulas in~$\sq H$.
\end{lemma}

\begin{proof}
The first statement holds because $\sq H$ is a leaf of a semi-saturation tree and not axiomatic. For the second statement, let $\lb x$ be a label of~$\sq G$, and let $\labels xA\in\sq H$. Since $\sq G$ is semi-saturated, we have $\labels xA\in\sq G$ or $\labels x{\nop A}\in\sq G$. The latter is impossible because $\sq G\subseteq\sq H$ and $\sq H$ is not axiomatic. The same argument works for~$\lb z$, because the formulas at $\lb z$ in $\sq G^+$ are those at $\lb{x_n}$ in~$\sq G$.
\end{proof}

\begin{remark}[Why we use cut]\label{rem:cut}
By \Cref{thm:cut}, the rule $\cutr$ is not needed for provability. But---maybe surprisingly---our proof search needs it. In the countermodel construction, we need to replace the new label $\lb z$ in~\eqref{eq:pathr} by $\lb{x_n}$ itself, and for this, $\lb z$ has to remain a copy of~$\lb{x_n}$. Suppose that the premise sequent $\sq H$ for $(\lb{x_0},\lb{x_n})$ contains $\labels{v_{m-1}}{\DIA A}$. Then it also contains~$\labels zA$. Without $\cutr$, it could happen that neither $\labels{x_n}A$ nor $\labels{x_n}{\nop A}$ is in~$\sq H$. Then $\lb z$ would not be a copy of $\lb{x_n}$ any more, and $\labels{v_{m-1}}{\DIA A}$ would become unhappy if we replace $\lb z$ by~$\lb{x_n}$. So the path from $\lb{x_0}$ to $\lb{x_n}$ would still be unhappy, and we would have to apply $\branchr$ to it again and again. But with $\cutr$, we have $\labels{x_n}A$ or $\labels{x_n}{\nop A}$ from the beginning. In the first case, $\labels zA$ is already there when $\lb{x_n}$ is copied, and nothing is added at~$\lb z$. In the second case we also have $\labels z{\nop A}$, and $\sq H$ is axiomatic.
\end{remark}

\subsection{Learned Sequents}
\label{sec:learned}

The \emph{learned sequents} are small trees that must not be found inside of the sequents that we construct during the proof (and countermodel) search. For this we need a notion of homomorphism.

\begin{definition}[Homomorphism]\label{def:hom}
For labels $\lb x$ and $\lb y$ we write $\lb x\lbleq\lb y$ if{f} every formula at $\lb x$ is also at~$\lb y$. We write $\lb x\lbeq\lb y$ if{f} $\lb x\lbleq\lb y$ and $\lb y\lbleq\lb x$. Let $\sq K$ and $\sq G$ be nice sequents. A \defn{homomorphism} $\hm\colon\sq K\to\sq G$ maps the labels of $\sq K$ to labels of~$\sq G$, such that
\begin{itemize}
\item $\lb x\lbleq\hmof x$ for all $\lb x\in\labelsof K$, and
\item if $\lb y$ is a child of $\lb x$ in $\sq K$, then $\hmof y$ is a proper descendant of $\hmof x$ in $\sq G$, at a distance $k\equiv1$.
\end{itemize}
We write $\sq K\into\sq G$ if{f} there is a homomorphism from $\sq K$ to~$\sq G$.
\end{definition}

A homomorphism need not be injective, and it need not map the root to the root. If $\hm\colon\sq K\to\sq G$ is a homomorphism, and $\lb y$ is a proper descendant of $\lb x$ in $\sq K$ at distance~$k$, then $\hmof y$ is a proper descendant of $\hmof x$ at a distance congruent to~$k$. Therefore, the composition of two homomorphisms is again a homomorphism. If $\sq K\subseteq\sq G$, then clearly $\sq K\into\sq G$.

So a single relational atom in a learned sequent stands for all paths whose length is congruent to~$1$. This must be reflected in the notion of provability for learned sequents:

\begin{definition}[Stretching, strongly provable]\label{def:stretch}
Let $\sq K$ be a nice sequent. A \defn{stretching} of $\sq K$ is obtained from $\sq K$ by replacing each relational atom $\accs xy$ by a path of some length $k\ge1$ with $k\equiv1$ from $\lb x$ to~$\lb y$, where all inner labels of this path are fresh. The numbers $k$ can be different for different relational atoms. We say that $\sq K$ is \defn{strongly provable} if{f} all stretchings of $\sq K$ are provable in~$\labK$.
\end{definition}

For example, $\sq K=\accs xy,\labels x{\DIA\nop a},\labels ya$ is provable, but not strongly provable. If $n-m=1$, then $\accs xu,\accs uy,\labels x{\DIA\nop a},\labels ya$ is a stretching of~$\sq K$, and it is not provable for $m\ge2$.

\begin{definition}[Learned sequents, blocked, open]\label{def:open}
Let $\LP$ be a finite set of nice sequents. We call them the \defn{learned sequents}. A nice sequent $\sq G$ is \defn{blocked} if{f} it is axiomatic or $\sq K\into\sq G$ for some $\sq K\in\LP$. We say that $\sq G$ is \defn{open} if{f} it is semi-saturated and not blocked.
\end{definition}

At the beginning of the search $\LP$ is empty, and only \Cref{a:learn} of \Cref{alg:search} below adds sequents to~$\LP$. We will show in \Cref{sec:soundness} (see \Cref{thm:sound}) that all sequents added to $\LP$ will be strongly provable, and therefore  also every blocked sequent is strongly provable (see \Cref{lem:transfer}). Thus,  blocked sequents are useless for finding a countermodel, and the search only visits open sequents.

\subsection{Loops}
\label{sec:loops}

Now let $\lb x$ and $\lb y$ be labels in an open sequent~$\sq G$. We ask the question under which circumstances we can add the relational atom~$\accs xy$, even if $\lb y$ is not a child of~$\lb x$. Such an additional atom will be called a \emph{loop} (see \Cref{def:loop}).
It must be possible to add a copy of $\treeofy y$ as a new branch at~$\lb x$, such that the result is still open.

\begin{notation}\label{not:intoi}
Let $\LX$ be the set of all labels of the sequents in $\LP$ (we assume that these sequents have disjoint sets of labels). For $\lb v\in\LX$, a label $\lb x$ of a nice sequent, and a number~$i$, we write $\treeofy v\intoi i\treeofy x$ if{f} there is a homomorphism $\hm\colon\treeofy v\to\treeofy x$ such that the distance from $\lb x$ to $\hmof v$ is congruent to~$i$. We write $\treeofy v\intoi i\treeofp x$ if{f} we have in addition $\hmof v\ne\lb x$.
\end{notation}

\begin{definition}\label{def:desc}
For labels $\lb x$ and $\lb y$ of a nice sequent, we say that \defn{$\lb y$ could be a child of~$\lb x$}, written as $\lb x\pdesc\lb y$  if{f}
\begin{enumerate}[leftmargin=3.5em]
\item[(\rn{P1})] for every formula $\fm{\DIA A}$ at $\lb x$, the formula $\fm A$ is at $\lb y$, and
\item[(\rn{P2})] for every $\lb v\in\LX$ and every $i$ with $\treeofy v\intoi i\treeofy y$, we have $\treeofy v\intoi{i+1}\treeofp x$.
\end{enumerate}
\end{definition}

So if we add $\accs xy$, then by (\rn{P1}) no formula is missing at~$\lb y$, and by (\rn{P2}) no new part of a learned sequent appears in the proper descendants of~$\lb x$. There are only finitely many cases for~$i$, because only its class modulo $n-m$ matters. For $\LP=\varnothing$ only (\rn{P1}) is left. In general, $\pdesc$ is neither reflexive nor transitive.

\begin{lemma}\label{lem:child}
Let $\sq G$ be semi-saturated, and let $\lb y$ be a child of $\lb x$ in~$\sq G$. Then $\lb x\pdesc\lb y$.
\end{lemma}

\begin{proof}
Condition (\rn{P1}) holds because all formulas $\labels x{\DIA A}$ are happy. Condition (\rn{P2}) holds because every label in $\treeofy y$ is a proper descendant of~$\lb x$, and its distance from $\lb x$ is its distance from $\lb y$ plus~$1$.
\end{proof}

\begin{definition}[Loop]\label{def:loop}
  Let $\sq G$ be an open sequent. A \defn{loop} of $\sq G$ is a relational atom $\accs xy$ with $\lb x,\lb y\in\labelsof G$, such that $\lb x\pdesc\lb y$, but $\lb y$ is not a child of $\lb x$ in~$\sq G$.
\end{definition}

  The next lemma is the main tool for loops. It says that a sequent $\sq L$ is open if each of its labels is a copy of a label in an open sequent~$\sq H$, provided that the children respect~$\pdesc$.

\begin{lemma}[Copy Lemma]\label{lem:copy}
Let $\sq H$ be an open sequent, let $\sq L$ be a nice sequent, and let $\cm\colon\labelsof L\to\labelsof H$ be a map such that
\begin{enumerate}[leftmargin=3.5em]
\item[(\rn{C1})] $\lb x\lbeq\cmof x$ for all $\lb x\in\labelsof L$, and
\item[(\rn{C2})] if $\lb y$ is a child of $\lb x$ in $\sq L$, then $\cmof x\pdesc\cmof y$.
\end{enumerate}
Then $\sq L$ is open.
\end{lemma}

The map $\cm$ need not be a homomorphism: if $\lb y$ is a child of $\lb x$ in~$\sq L$, then $\cmof y$ need not be a descendant of~$\cmof x$. This is what we need for loops.

\begin{proof}
\emph{Claim~1: $\sq L$ is semi-saturated and not axiomatic.}\\ By (\rn{C1}) the formulas at $\lb x$ are the same as at~$\cmof x$. So we only have to show that the formulas $\labels x{\DIA A}$ are happy in~$\sq L$. Let $\labels x{\DIA A}\in\sq L$, and let $\lb y$ be a child of~$\lb x$. Then $\fm{\DIA A}$ is at~$\cmof x$. By (\rn{C2}) and~(\rn{P1}), $\fm A$ is at~$\cmof y$, and hence at~$\lb y$.

\emph{Claim~2: For all $\lb v\in\LX$, all $\lb x\in\labelsof L$, and all~$i$:
$
\mbox{if $\treeofy v\intoi i\treeofy x$ then $\treeofy v\intoi i\treeofm x$.}
$}
I.e., if a part of a learned sequent can be found in the descendants of $\lb x$ in $\sq L$, then it can also be found in the descendants of $\cmof x$ in~$\sq H$. We use induction on the number of labels in $\treeofy v$, and for a fixed $\lb v$, on the height of~$\treeofy x$. Let $\hm\colon\treeofy v\to\treeofy x$ be a homomorphism such that the distance from $\lb x$ to $\hmof v$ is congruent to~$i$. We have to consider two cases:
\begin{itemize}
\item $\hmof v\ne\lb x$. Let $\lb y$ be the child of $\lb x$ with $\hmof v$ in~$\treeofy y$. Then $\treeofy v\intoi{i-1}\treeofy y$. By induction hypothesis for $\lb v$ and~$\lb y$, we have $\treeofy v\intoi{i-1}\treeofm y$. Since $\cmof x\pdesc\cmof y$ by~(\rn{C2}), we get $\treeofy v\intoi i\treeofpm x$ by~(\rn{P2}).
\item $\hmof v=\lb x$. Then $i\equiv0$. Let $\lb{w_1},\ldots,\lb{w_k}$ be the children of $\lb v$, for some $k\ge0$. For every $j$, the label $\hmof{w_j}$ is a proper descendant of~$\lb x$, at a distance congruent to~$1$. Let $\lb{y_j}$ be the child of $\lb x$ with $\hmof{w_j}$ in $\treeofy{y_j}$. Then $\treeofy{w_j}\intoi0\treeofy{y_j}$. By induction hypothesis for $\lb{w_j}$ and $\lb{y_j}$, we have $\treeofy{w_j}\intoi0\treeofm{y_j}$. Since $\cmof x\pdesc\cmof{y_j}$ by~(\rn{C2}), we get $\treeofy{w_j}\intoi1\treeofpm x$ by~(\rn{P2}). So there is a homomorphism $\hm_j\colon\treeofy{w_j}\to\treeofm x$ such that $\hm_j(\lb{w_j})$ is a proper descendant of $\cmof x$ at a distance congruent to~$1$. Now we put these homomorphisms together. We define $\hm'(\lb v)=\cmof x$, and $\hm'(\lb u)=\hm_j(\lb u)$ if $\lb u$ is in~$\treeofy{w_j}$. This is a homomorphism from $\treeofy v$ to $\treeofm x$, because $\lb v\lbleq\hmof v=\lb x\lbeq\cmof x$. It maps $\lb v$ to~$\cmof x$, and therefore $\treeofy v\intoi0\treeofm x$.
\end{itemize}

\emph{Claim~3: There is no $\sq K\in\LP$ with $\sq K\into \sq L$.}\\ By way of contradiction, assume we have  a homomorphism  $\hm\colon\sq K\to\sq L$ for some $\sq K\in\LP$. Let $\lb v$ be the root of $\sq K$ and $\lb x=\hmof v$. Then $\sq K=\treeofy v\intoi0\treeofy x$. By Claim~2, $\sq K\intoi0\treeofm x$, and hence $\sq K\into\sq H$. But $\sq H$ is open.
\end{proof}

\subsection{Demands and Dead Ends}
\label{sec:demands}

We do not add the loops of $\sq G$ to the sequent $\sq G$ itself, which remains a tree. But we consider the sequents that we would get if we added all of them.

\begin{definition}[$\Gst$ and $\Gsk$]\label{def:Gstar}
We define $\Gst$ to be obtained from $\sq G$ by adding all loops of~$\sq G$. For $k\ge1$, we write $\Gsk$ for the part of $\Gst$ in which only the first $k$ labels of $\sq G$ occur, where the labels are ordered in the way in which they have been created (and labels that are created in the same step are ordered arbitrarily).
\end{definition}

Note that $\lb y$ can be any label of~$\sq G$, and not only an ancestor of~$\lb x$. The loops of $\sq G$ depend on~$\LP$: if something new is learned, then some of them can disappear. So a loop is only a guess, and we say that it is \emph{wrong} if the search gets stuck because of it.

By \Cref{lem:child}, the relational atoms of $\Gst$ are exactly the $\accs xy$ with $\lb x\pdesc\lb y$. In $\Gsk$, all formulas are happy, except maybe those of the shape~$\fm{\BOX A}$. For $\fm{\DIA A}$ this follows from~(\rn{P1}), and for the others it follows because $\sq G$ is semi-saturated and not axiomatic. So we only have to take care of the following \emph{demands}.

\begin{definition}[Demand]\label{def:demand}
Let $\sq G$ be open. A \defn{demand} $\dlt$ of $\Gsk$ is a labelled formula $\labels x{\BOX A}$ in $\Gsk$, or a path $\pth{\lb{x_0},\ldots,\lb{x_n}}$ of length $n$ in~$\Gsk$. We say that a demand has an \defn{attached witness} in $\sq G$ if{f}
\begin{itemize}
\item for $\labels x{\BOX A}$: there is a child $\lb y$ of $\lb x$ in $\sq G$ with $\labels yA\in\sq G$;
\item for $\pth{\lb{x_0},\ldots,\lb{x_n}}$: there are $\lb{v_1},\ldots,\lb{v_{m-1}}\in\labelsof G$ such that, with $\lb{v_0}=\lb{x_0}$, each $\lb{v_{j+1}}$ is a child of $\lb{v_j}$ in $\sq G$, and $\lb{v_{m-1}}\pdesc\lb{x_n}$.
\end{itemize}
\end{definition}

By \Cref{lem:child}, a demand with an attached witness is happy in~$\Gst$. But it need not be happy in~$\Gsk$, because the witness need not be among the first $k$ labels. Conversely, a demand can be happy because of loops, without an attached witness.

The premise sequents of $\sq G$ at a path $\pth{\lb{x_0},\ldots,\lb{x_n}}$ are the premise sequents at the pair $(\lb{x_0},\lb{x_n})$. A \defn{dead end} is an open sequent $\sq G$ with a demand~$\dlt$ of~$\Gst$, such that all premise sequents of $\sq G$ at $\dlt$ are blocked. Then this demand cannot be made happy, and we want to learn why. If $\dlt$ is a formula, then $\sq G$ is provable. But if $\dlt$ is a path that uses loops, then it is possible that $\sq G$ is not provable, and that only one of the loops was wrong. Therefore, we first replace this path by a real one.

\begin{construction}\label{con:unloop}
Let $\sq G$ be open, and let $\dlt$ be a demand of~$\Gst$. We define a sequent $\sq G_\dlt$ with a demand $\dlt'$ as follows. If $\dlt$ is a formula, or if $\dlt=\pth{\lb{x_0},\ldots,\lb{x_n}}$ where each $\lb{x_{i+1}}$ is a child of $\lb{x_i}$ in~$\sq G$, then $\sq G_\dlt=\sq G$ and $\dlt'=\dlt$. Otherwise,
\[
\sq G_\dlt=\sq G,\accs{x_0}{y_1},\accs{y_1}{y_2},\ldots,\accs{y_{n-1}}{y_n},\treeofy{y_n}\qquand\dlt'=\pth{\lb{x_0},\lb{y_1},\ldots,\lb{y_n}}
\]
where $\lb{y_1},\ldots,\lb{y_{n-1}}$ are fresh labels with the same formulas as $\lb{x_1},\ldots,\lb{x_{n-1}}$, respectively, and $\treeofy{y_n}$ is a copy of $\treeofy{x_n}$ with fresh labels, such that $\lb{y_n}$ is the copy of~$\lb{x_n}$.
\end{construction}

\begin{lemma}\label{lem:unloop}
Let $\sq G$ be open, and let $\dlt$ be a demand of~$\Gst$. Then $\sq G_\dlt$ is open. If $\sq G$ with $\dlt$ is a dead end, then all premise sequents of $\sq G_\dlt$ at $\dlt'$ are blocked.
\end{lemma}

\begin{proof}
If $\sq G_\dlt=\sq G$, there is nothing to show. Otherwise, let $\cm\colon\labelsof{G_\dlt}\to\labelsof G$ be a map that maps every copy to its original, and every other label to itself. We apply the Copy \Cref{lem:copy}. Condition (\rn{C1}) is clear. For (\rn{C2}), we use \Cref{lem:child} for the atoms of $\sq G$ and of~$\treeofy{y_n}$. For the atoms $\accs{x_0}{y_1},\ldots,\accs{y_{n-1}}{y_n}$ we use $\lb{x_0}\pdesc\lb{x_1}\pdesc\cdots\pdesc\lb{x_n}$. So $\sq G_\dlt$ is open.

For the second statement, suppose that there is a premise sequent $\sq H'$ of $\sq G_\dlt$ at $\dlt'$ that is not blocked. Let $\sq H$ be obtained from $\sq H'$ by removing the labels $\lb{y_1},\ldots,\lb{y_{n-1}}$ and all labels in~$\treeofy{y_n}$. By \Cref{lem:premise}, $\sq H'$ is semi-saturated. So $\sq H$ is still semi-saturated, because we have only removed some branches. Since $\treeofy{y_n}$ is a copy of~$\treeofy{x_n}$, we have (up to renaming) $\sq G^+\subseteq\sq H$, where $\sq G^+$ is as in~\eqref{eq:gplus}, and both sequents have the same labels and the same relational atoms. And $\sq H$ is not axiomatic, because $\sq H\subseteq\sq H'$. So by \Cref{lem:minimal}, $\sq H$ is a premise sequent of $\sq G$ at~$\dlt$, and therefore it is blocked. Hence, $\sq K\into\sq H\subseteq\sq H'$ for some $\sq K\in\LP$. So $\sq H'$ is blocked, which is a contradiction.
\end{proof}

So if $\sq G$ with $\dlt$ is a dead end, then we can learn the sequent~$\sq G_\dlt$. In \Cref{sec:soundness} we show that it is strongly provable.

\needspace{18\baselineskip}  %
\subsection{The Full Algorithm}
\label{sec:algorithm}

We can now put everything together.

\begin{algorithm}[Proof search]\label{alg:search}
Let $\fm F$ be a formula. We start with $\LP=\varnothing$ in \Cref{a:start}.
\begin{enumerate}[(1)]
\item\label[step]{a:start} \textbf{Start.} Let $\sq H_1,\ldots,\sq H_l$ be a semi-saturation of~$\labels rF$. If all $\sq H_i$ are blocked, then terminate.\\ The formula $\fm F$ is \textbf{provable} in $\labK$ (see \Cref{sec:soundness}).\\ Otherwise choose an open $\sq H_i$, let $\sq G=\sq H_i$, and go to \Cref{a:stop}.
\item\label[step]{a:stop} \textbf{Stop.} If $\Gsk$ is happy for some~$k\ge1$, then terminate.\\ The formula $\fm F$ is \textbf{not provable}, and $\Gsk$ defines a countermodel (see \Cref{sec:completeness}).\\ Otherwise go to \Cref{a:extend}.
\item\label[step]{a:extend} \textbf{Extend.} Let $k$ be the smallest number such that $\Gsk$ has an unhappy demand without an attached witness in~$\sq G$, and let $\dlt$ be such a demand of~$\Gsk$. If all premise sequents of $\sq G$ at $\dlt$ are blocked, then $\sq G$ with $\dlt$ is a dead end, and we go to \Cref{a:learn}. Otherwise choose an open premise sequent $\sq H$ of $\sq G$ at~$\dlt$, replace $\sq G$ by~$\sq H$, and go to \Cref{a:stop}.
\item\label[step]{a:learn} \textbf{Learning.} Add the sequent $\sq G_\dlt$ from \Cref{con:unloop} to~$\LP$. If $\sq G$ is now blocked, then undo the last applications of \Cref{a:extend}, until $\sq G$ is open again. If this is not possible, then go to \Cref{a:start}. Otherwise go to \Cref{a:stop}.
\end{enumerate}
\end{algorithm}

If $\sq G_\dlt=\sq G$ in \Cref{a:learn}, then $\sq G$ is blocked after this step. Otherwise, it can be that only one of the loops in $\Gst$ is now forbidden, and that $\sq G$ is still open. If $\sq G$ is blocked, then we go back to the last version of $\sq G$ that is still open. Every version is contained in all later ones. So if one of them is blocked, then all later ones are blocked, too.

When \Cref{a:extend} is reached, there is always a demand~$\dlt$ as required. For $k=\sizeof{\labelsof G}$ we have $\Gsk=\Gst$, and this sequent is not happy because of \Cref{a:stop}. So it has an unhappy demand, and this demand has no attached witness, because otherwise it would be happy in~$\Gst$.

\begin{remark}[Learning smaller sequents]\label{rem:small}
In \Cref{a:learn}, we can also learn a smaller sequent $\sq K$ instead of~$\sq G_\dlt$. This is better, because a smaller sequent blocks more sequents. We start with $\sq K=\sq G_\dlt$. Then we can remove formulas from~$\sq K$, and we can remove labels from $\sq K$ together with all their descendants, as long as $\dlt'$ is still in $\sq K$, and there is a semi-saturation tree for~$\sq K^+$ (as in \Cref{def:premise}, for~$\dlt'$) that adds formulas only at new labels, and whose leaves are all blocked. For $\sq K=\sq G_\dlt$ this just means that all premise sequents of $\sq K$ at $\dlt'$ are blocked. But when we remove formulas, then $\sq K$ is in general not semi-saturated any more. Learning smaller sequents does not change our results. For soundness (\Cref{thm:sound}), we only need this semi-saturation tree (see \Cref{lem:deadend}). For termination (\Cref{thm:term}), we need that no sequent that has been learned before has a homomorphism to~$\sq K$. This is the case because $\sq K\into\sq G_\dlt$ and $\sq G_\dlt$ is open. In the examples below, we always learn such smaller sequents.
\end{remark}

\begin{remark}[Backtracking]
In \Cref{a:start,a:extend} we choose only one open sequent, and there is no backtracking. The other premise sequents are tried later, if the chosen one has been undone. We also do not have to correct wrong loops: the relation $\pdesc$ depends on~$\LP$, and so the wrong loops disappear when something new is learned.
\end{remark}

\begin{remark}[Why \Cref{a:learn} goes back to \Cref{a:stop}]\label{rem:back}
After \Cref{a:learn} we cannot go to \Cref{a:extend} directly, because it can happen that $\Gst$ has become happy, and then there is no demand~$\dlt$. The reason is that the relation~$\pdesc$ becomes smaller when $\LP$ becomes bigger. So an unhappy path that uses a wrong loop can disappear from~$\Gst$, without getting a witness. If some steps have been undone, it is the same: the earlier version of $\sq G$ was not happy when we visited it before, but at that time we had fewer learned sequents.
\end{remark}

\subsection{Examples}
\label{sec:ex}

In the following examples, we do not show all formulas of the sequents. In particular, we do not show the formula $\fm F$ itself. Remember that the formulas in a sequent are those that should be false in the countermodel, and that for every relevant formula $\fm A$, there is $\fm A$ or $\fm{\nop A}$ at every label. If the other rules do not determine which of the two it is, then it is chosen by a $\cutr$ (see \Cref{rem:cut}), and we only show one choice.

\begin{example}[A small countermodel]\label{ex:small}
Let $m\ge2$ and $\fm F=\fm{\DIA\nop a\OR\BOX\BOX a}$. In \Cref{a:start} we can choose $\sq G=\set{\labels1{\DIA\nop a},\labels1{\BOX\BOX a},\labels1a}$. The first two formulas come from the rule~$\OR$. The third one comes from a $\cutr$ on~$\fm a$, which gives us the choice between $\labels1a$ and~$\labels1{\nop a}$. The formula $\labels1{\BOX\BOX a}$ is unhappy, and we choose the premise sequent with the new label $\lb2$ and the formulas $\labels2{\nop a}$, $\labels2{\BOX a}$, $\labels2{\BOX\BOX a}$, where the last one comes from a $\cutr$ again. Since $\LP=\varnothing$, we have $\lb1\pdesc\lb2$ and $\lb2\pdesc\lb1$ and $\lb2\pdesc\lb2$, but not $\lb1\pdesc\lb1$, because of $\labels1{\DIA\nop a}$ and~$\labels1a$. Now all formulas are happy: for $\labels2{\BOX a}$ we use the loop from $\lb2$ to~$\lb1$, where we need that we have chosen~$\labels1a$. All paths of length~$n$ are also happy, because for all $j\ge2$ there are paths of length $j$ between any two labels. So we have a countermodel with two worlds, and nothing is learned.
\end{example}

\begin{figure}[!t]
\centering\small
\setlength{\tabcolsep}{5pt}
\begin{tabular}{@{}c@{\quad}l@{\quad}ll@{}}
 & the sequent $\sq G$ & dead end & what is learned\\\hline
\rule{0pt}{2.8ex}1 & $\labels1{\DIA\DIA\nop a},\labels1{\DIA\nop a},\labels1{\nop a},\labels1{\BOX\BOX\BOX a}$ & $\pth{\lb1,\lb2,\lb3,\lb4}$: axiomatic, & $\sq K_1=\accs ry,\accs yz,\accs zu,$\\
 & $\labels2{\DIA\nop a},\labels2{\nop a},\labels2{\BOX\BOX a},\labels2{\BOX\BOX\BOX a}$ & because of $\fm{\nop a},\fm a$ & $\phantom{\sq K_1={}}\labels r{\DIA\DIA\nop a},\labels ua$\\
 & $\labels3{\nop a},\labels3{\BOX a},\labels3{\BOX\BOX a},\labels3{\BOX\BOX\BOX a}$ & \\
 & $\labels4a,\labels4{\BOX a},\labels4{\BOX\BOX a},\labels4{\BOX\BOX\BOX a}$ & \\[1ex]
2 & as before, without $\lb4$ & $\labels3{\BOX a}$: blocked by $\sq K_1$ & $\sq K_2=\accs ry,\accs yz,\labels r{\DIA\DIA\nop a},\labels z{\BOX a}$\\[1ex]
3 & as before, without $\lb3$ & $\labels2{\BOX\BOX a}$: blocked by $\sq K_2$ & $\sq K_3=\accs ry,\labels r{\DIA\DIA\nop a},\labels y{\BOX\BOX a}$\\[1ex]
4 & as before, without $\lb2$ & $\labels1{\BOX\BOX\BOX a}$: blocked by $\sq K_3$ & $\sq K_4=\labels r{\DIA\DIA\nop a},\labels r{\BOX\BOX\BOX a}$\\[1ex]
\multicolumn{4}{@{}l@{}}{Now all sequents in the semi-saturation of $\labels rF$ are axiomatic or blocked by $\sq K_4$, so $\fm F$ is provable.}
\end{tabular}
\caption{The run for the axiom $\fm F=\fm{\DIA\DIA\nop a\OR\BOX\BOX\BOX a}$ in $\K^2_3$. The label $\lb{i+1}$ is the only child of the label~$\lb i$.}
\label{tab:axiom}
\end{figure}

\begin{figure}[!t]
  \newcommand{\learnedas}[1]{\rlap{$\qquad(\sq K_#1)$}}
  \vskip-6ex
\[
\vlderivation{
\vlin{\OR}{}{\labels r{\DIA\DIA\nop a\OR\BOX\BOX\BOX a}}{
\vlin{\BOX}{}{\labels r{\DIA\DIA\nop a},\labels r{\BOX\BOX\BOX a}\learnedas4}{
\vlin{\BOX}{}{\accs ry,\labels r{\DIA\DIA\nop a},\labels y{\BOX\BOX a}\learnedas3}{
\vlin{\BOX}{}{\accs ry,\accs yz,\labels r{\DIA\DIA\nop a},\labels z{\BOX a}\learnedas2}{
\vlin{\Rxx23}{}{\accs ry,\accs yz,\accs zu,\labels r{\DIA\DIA\nop a},\labels ua\learnedas1}{
\vlin{\DIA}{}{\accs rv,\accs vu,\labels r{\DIA\DIA\nop a},\labels ua}{
\vlin{\DIA}{}{\accs vu,\labels v{\DIA\nop a},\labels ua}{
\vlin{\axr}{}{\labels u{\nop a},\labels ua}{
\vlhy{}}}}}}}}}
}
\]
\vskip-2ex
\caption{The proof of $\fm{\DIA\DIA\nop a\OR\BOX\BOX\BOX a}$ that is obtained from the learned sequents in \Cref{tab:axiom}. The four sequents marked with $\sq K_1,\ldots,\sq K_4$ are exactly these learned sequents. In each line, we show only what is needed further up.}
\label{fig:proof}
\end{figure}

\begin{example}[An axiom]\label{ex:axiom}
Let $m=2$ and $n=3$, and let $\fm F=\fm{\DIA\DIA\nop a\OR\BOX\BOX\BOX a}$. \Cref{tab:axiom} shows a run of the algorithm, with one entry for each dead end. When $\lb4$ has been added, all formulas are happy. But the path $\pth{\lb1,\lb2,\lb3,\lb4}$ is unhappy. In every premise sequent, there is a label $\lb v$ with $\labels v{\DIA\nop a}$, and a child $\lb z$ of $\lb v$ with $\labels z{\nop a}$. But $\lb z$ is a copy of~$\lb4$, and we have~$\labels4a$. So we have a dead end, and we learn~$\sq K_1$ (see \Cref{rem:small}). After this, $\lb4$ is removed, and $\labels3{\BOX a}$ is unhappy again. But now every new descendant of $\lb3$ with $\fm a$ gives a sequent that is blocked by~$\sq K_1$. The other entries are similar. The learned sequents can be put together to a proof of $\labels rF$ in~$\labK$, which is shown in \Cref{fig:proof}. In general, this is done as in the proof of \Cref{lem:deadend}. %
\end{example}

\begin{example}[A wrong loop]\label{ex:wrong}
Let $m=2$ and $n=3$ again, and let $\fm F=\fm{\DIA\DIA\nop a\OR(a\OR\BOX\BOX b)}$. A run is shown in \Cref{fig:wrong}. After two extensions, we have the sequent $\sq G$ on the left. There is no formula $\fm{\DIA A}$ at~$\lb3$, and $\LP$ is empty. So we have $\lb3\pdesc\lb1$. This makes $\labels3{\BOX a}$ happy, because of~$\labels1a$. But this loop is wrong. The path $\pth{\lb1,\lb2,\lb3,\lb1}$ is unhappy, and each premise sequent is axiomatic, for the same reason as in \Cref{ex:axiom}. So we have a dead end. We replace the path by a real one, which gives the sequent $\sq G_\dlt$ in the middle, and we learn the same sequent $\sq K_1$ as before. Now $\lb3\npdesc\lb1$, because for the label $\lb u$ of $\sq K_1$ we have $\treeofy u\intoi0\treeofy1$, but $\lb3$ has no proper descendant with~$\fm a$. The sequent $\sq G$ is still open, so nothing is undone. But without the loop, $\labels3{\BOX a}$ is unhappy, and since all new descendants of $\lb3$ with $\fm a$ are forbidden by~$\sq K_1$, we have the dead ends 2 and 3 from \Cref{tab:axiom} again. Now only $\lb1$ is left, and we choose the premise sequent in which $\fm{\DIA\DIA\nop a}$ is at~$\lb2$. This gives the countermodel on the right.
\end{example}

\begin{figure}[!t]
\centering
\begin{tikzpicture}[scale=.95]
\begin{scope}
\node[nd] (1) at (0,0) {$\lb1$}; \node[fm,right=2pt of 1] {$\fm{\DIA\DIA\nop a},\fm{\DIA\nop a},\fm a$};
\node[nd] (2) at (0,1.5) {$\lb2$}; \node[fm,right=9pt of 2] {$\fm{\DIA\nop a},\fm{\nop a},\fm{\BOX\BOX a}$};
\node[nd] (3) at (0,3) {$\lb3$}; \node[fm,right=9pt of 3] {$\fm{\nop a},\fm{\BOX a},\fm{\BOX\BOX a}$};
\draw[Rr] (1)--(2); \draw[Rr] (2)--(3);
\draw[Ff] (2) to[out=20,in=-20,looseness=5] (2); \draw[Ff] (3) to[out=20,in=-20,looseness=5] (3);
\draw[Ff] (3) to[bend right=35] (2); \draw[Bf] (3) to[bend right=50] (1);
\node[st] at (.6,-.8) {$\sq G$, with $\LP=\varnothing$};
\end{scope}
\begin{scope}[xshift=5cm]
\node[nd] (1) at (0,0) {$\lb1$}; \node[nd] (2) at (-.65,1) {$\lb2$}; \node[nd] (3) at (-.65,2) {$\lb3$};
\node[nd,very thick] (1b) at (0,0) {$\lb1$}; \node[fm,right=2pt of 1b] {$\fm{\DIA\DIA\nop a}$};
\node[nd,very thick] (y1) at (.65,1) {$\lb{y_1}$}; \node[nd,very thick] (y2) at (.65,2) {$\lb{y_2}$};
\node[nd,very thick] (y3) at (.65,3) {$\lb{y_3}$}; \node[fm,right=2pt of y3] {$\fm a$};
\node[nd] (z2) at (.65,4) {$\lb{2'}$}; \node[nd] (z3) at (.65,5) {$\lb{3'}$};
\draw[Rr] (1)--(2); \draw[Rr] (2)--(3); \draw[Rr,very thick] (1b)--(y1); \draw[Rr,very thick] (y1)--(y2); \draw[Rr,very thick] (y2)--(y3);
\draw[Rr] (y3)--(z2); \draw[Rr] (z2)--(z3);
\node[st] at (0,-.8) {$\sq G_\dlt$ for $\dlt=\pth{\lb1,\lb2,\lb3,\lb1}$};
\end{scope}
\begin{scope}[xshift=9.4cm]
\node[nd] (1) at (0,0) {$\lb1$}; \node[fm,right=2pt of 1] {$\fm{\DIA\DIA\nop a},\fm{\DIA\nop a},\fm a$};
\node[nd] (2) at (0,1.5) {$\lb2$}; \node[fm,right=9pt of 2] {$\fm{\DIA\DIA\nop a},\fm{\DIA\nop a},\fm{\nop a}$};
\draw[Rr] (1)--(2); \draw[Ff] (2) to[out=20,in=-20,looseness=5] (2);
\node[st] at (.9,-.8) {$\Gst$, with $\LP=\set{\sq K_1,\sq K_2,\sq K_3}$};
\end{scope}
\end{tikzpicture}
\caption{The search for $\fm F=\fm{\DIA\DIA\nop a\OR(a\OR\BOX\BOX b)}$ in $\K^2_3$. Solid arrows are the relational atoms, and dashed arrows are the loops given by~$\pdesc$. The wrong loop is red. All labels also have $\fm b$, $\fm{\BOX b}$, and~$\fm{\BOX\BOX b}$. In the middle, the learned sequent $\sq K_1$ is drawn in bold.}
\label{fig:wrong}
\end{figure}

\section{Termination}
\label{sec:termination}

There are two things to show: the search terminates as long as nothing new is learned, and we learn only finitely often. For the second part we use Kruskal's Theorem.

\begin{definition}\label{def:peq}
For labels $\lb x$ and $\lb y$ of nice sequents we write $\lb x\peq\lb y$ if{f} $\lb x\lbeq\lb y$, and for all $\lb v\in\LX$ and all~$i$ we have $\treeofy v\intoi i\treeofp x$ if and only if $\treeofy v\intoi i\treeofp y$.
\end{definition}

So $\lb x\peq\lb y$ says that $\lb x$ and $\lb y$ behave in the same way, whereas $\lb x\pdesc\lb y$ says that $\lb y$ could be a child of~$\lb x$. In particular, $\lb x\peq\lb y$ is not the same as having $\lb x\pdesc\lb y$ and $\lb y\pdesc\lb x$. Both directions fail in \Cref{ex:small}: there we have $\lb1\pdesc\lb2$ and $\lb2\pdesc\lb1$, but not $\lb1\peq\lb2$, because $\fm a$ is only at~$\lb1$. And we have $\lb1\peq\lb1$, but not $\lb1\pdesc\lb1$. The connection between the two relations is given by \Cref{lem:classes} below.

The relation $\peq$ is an equivalence relation. For a fixed $\LP$, it has only finitely many equivalence classes, because there are only finitely many sets of relevant formulas, and only finitely many pairs of a $\lb v\in\LX$ and an $i$ modulo~$n-m$.

\begin{lemma}\label{lem:classes}
If $\lb x\peq\lb{x'}$ and $\lb y\peq\lb{y'}$, then $\lb x\pdesc\lb y$ if and only if $\lb{x'}\pdesc\lb{y'}$.
\end{lemma}

\begin{proof}
For (\rn{P1}) this is clear. For (\rn{P2}) it suffices to show that $\treeofy v\intoi i\treeofy y$ depends only on the equivalence class of~$\lb y$. We have $\treeofy v\intoi i\treeofy y$ if and only if $\treeofy v\intoi i\treeofp y$ or there is a homomorphism from $\treeofy v$ to $\treeofy y$ that maps $\lb v$ to~$\lb y$. The latter holds if and only if $i\equiv0$ and $\lb v\lbleq\lb y$ and $\treeofy w\intoi1\treeofp y$ for every child $\lb w$ of~$\lb v$.
\end{proof}

\begin{lemma}\label{lem:round-term}
Between two applications of \Cref{a:learn}, \Cref{alg:search} makes only finitely many steps.
\end{lemma}

\begin{proof}
Suppose not. Then from some point on $\LP$ does not change any more, and we get an infinite sequence $\sq G_0,\sq G_1,\sq G_2,\ldots$ of open sequents, where $\sq G_{j+1}$ is a premise sequent of~$\sq G_j$. By \Cref{lem:premise}, the formulas at a label never change. The tree $\treeofp x$ of a label $\lb x$ can become bigger. So if $\treeofy v\intoi i\treeofp x$ holds in~$\sq G_j$, then it also holds in all later sequents. Hence, the equivalence class of $\lb x$ with respect to $\peq$ can change only finitely often. We call the last one the \emph{final class} of~$\lb x$. Since there are only finitely many classes, there is a number $k$ such that the final class of every label is also the final class of one of the first $k$ labels. Let $j_0$ be such that in $\sq G_{j_0}$ these first $k$ labels are present, and have reached their final classes.

From now on, we only consider the $\sq G_j$ with $j\ge j_0$, and we write $\Gsk$ for the part of $\sq G_j^\star$ with the first $k$ labels. By \Cref{lem:classes}, $\Gsk$ is the same for all these~$j$. In particular, it always has the same demands, and there are only finitely many of them. Since the algorithm does not stop, there is at least one unhappy demand of~$\Gsk$. We show the following three claims.

\emph{Claim 1: if a demand of $\Gsk$ has an attached witness in $\sq G_j$, then the same labels are an attached witness in $\sq G_{j+1}$.} For the formulas this is clear. Consider a path $\pth{\lb{x_0},\ldots,\lb{x_n}}$ with the witness $\lb{v_1},\ldots,\lb{v_{m-1}}$. We only have to show that $\lb{v_{m-1}}\pdesc\lb{x_n}$ still holds in $\sq G_{j+1}$. Condition~(\rn{P1}) only depends on formulas. For~(\rn{P2}), let $\treeofy v\intoi i\treeofy{x_n}$ in~$\sq G_{j+1}$. Then this also holds in $\sq G_j$, because the class of $\lb{x_n}$ is final (see the proof of \Cref{lem:classes}). So we have $\treeofy v\intoi{i+1}\treeofp{v_{m-1}}$ in $\sq G_j$, and therefore also in~$\sq G_{j+1}$.

\emph{Claim 2: if \Cref{a:extend} is applied to $\sq G_j$ with a demand $\dlt$ of $\Gsk$, then $\dlt$ has an attached witness in $\sq G_{j+1}$.} If $\dlt$ is a formula, then the new label $\lb y$ is the witness. Let $\dlt=\pth{\lb{x_0},\ldots,\lb{x_n}}$. We take the new labels $\lb{v_1},\ldots,\lb{v_{m-1}}$, and we have to show $\lb{v_{m-1}}\pdesc\lb{x_n}$ in~$\sq G_{j+1}$ (where $\lb{v_0}=\lb{x_0}$ if $m=1$). The new label $\lb z$ is a child of $\lb{v_{m-1}}$. So $\lb{v_{m-1}}\pdesc\lb z$ by \Cref{lem:child}. We have $\lb z\lbeq\lb{x_n}$ by \Cref{lem:premise}, and this implies (\rn{P1}). For~(\rn{P2}), let $\treeofy v\intoi i\treeofy{x_n}$ in~$\sq G_{j+1}$. Then this also holds in~$\sq G_j$, because the class of $\lb{x_n}$ is final. Since $\treeofy z$ is a copy of the tree of $\lb{x_n}$ in $\sq G_j$, we have $\treeofy v\intoi i\treeofy z$, and hence $\treeofy v\intoi{i+1}\treeofp{v_{m-1}}$.

\emph{Claim 3: from some $j_1\ge j_0$ on, every unhappy demand of $\Gsk$ has an attached witness.} Suppose that in $\sq G_j$ there is an unhappy demand of $\Gsk$ without an attached witness. Then \Cref{a:extend} picks a demand $\dlt$ of some $\sq G^\star_{k'}$ with $k'\le k$, because it uses the smallest possible number. This $\dlt$ is also a demand of~$\Gsk$, and it has no attached witness in~$\sq G_j$. By Claim~2 it has one in~$\sq G_{j+1}$, and by Claim~1 it keeps it. Since $\Gsk$ has only finitely many demands, this happens only finitely often.

Now let $\dlt$ be an unhappy demand of $\Gsk$. It has an attached witness in~$\sq G_{j_1}$. We consider a $j\ge j_1$ such that in $\sq G_j$ the labels of this witness have reached their final classes. By Claim~1, they are still an attached witness for~$\dlt$. We replace each of these labels by one of the first $k$ labels that has the same class. By \Cref{lem:classes}, this does not change the relation~$\pdesc$. For a path $\pth{\lb{x_0},\ldots,\lb{x_n}}$ we have $\lb{x_0}\pdesc\lb{v_1}\pdesc\cdots\pdesc\lb{v_{m-1}}\pdesc\lb{x_n}$ by \Cref{lem:child}, and so we get a path of length $m$ from $\lb{x_0}$ to $\lb{x_n}$ in~$\Gsk$. For a formula $\labels x{\BOX A}$, we get a label $\lb y$ in $\Gsk$ with $\lb x\pdesc\lb y$ and with $\fm A$ at~$\lb y$. So $\dlt$ is happy in~$\Gsk$, which is a contradiction.
\end{proof}

\begin{lemma}[Kruskal's Theorem]\label{lem:kruskal}
Let $\sq K_1,\sq K_2,\ldots$ be an infinite sequence of nice sequents. Then there are $i<j$ with $\sq K_i\into\sq K_j$.
\end{lemma}

\begin{proof}
We label each node $\lb x$ of a nice sequent with the set of formulas at $\lb x$ and with the distance from the root to $\lb x$ modulo~$n-m$. Then nice sequents are finite trees whose nodes are labelled with elements of a finite set. By Kruskal's Theorem~\cite{Kruskal:60} there are $i<j$ and a map $\hm$ from $\sq K_i$ to $\sq K_j$ that preserves the labelling, and maps proper descendants of $\lb x$ to proper descendants of~$\hmof x$. If $\lb y$ is a child of~$\lb x$, then the distances of $\hmof x$ and $\hmof y$ from the root of $\sq K_j$ are congruent to those of $\lb x$ and $\lb y$ from the root of~$\sq K_i$. So the distance from $\hmof x$ to $\hmof y$ is congruent to~$1$, and $\hm$ is a homomorphism.
\end{proof}

\begin{theorem}\label{thm:term}
\Cref{alg:search} terminates for every formula $\fm F$.
\end{theorem}

\begin{proof}
Otherwise, by \Cref{lem:round-term}, it learns infinitely many sequents $\sq K_1,\sq K_2,\ldots$ Let $i<j$. When $\sq K_j$ is learned, $\sq K_i$ is already in~$\LP$, and $\sq K_j$ is open by \Cref{lem:unloop}. Hence $\sq K_i\ninto\sq K_j$ for all $i<j$. This contradicts \Cref{lem:kruskal}.
\end{proof}

\section{Completeness}
\label{sec:completeness}

If the search ends in \Cref{a:stop} of \Cref{alg:search}, then we immediately obtain a countermodel.

\begin{theorem}\label{thm:complete}
If \Cref{alg:search} terminates in \Cref{a:stop} with $\Gsk$, then the model of $\Gsk$ is a finite $\Kmn$-model in which $\fm F$ is false at some world. So $\fm F$ is not a theorem of~$\Kmn$.
\end{theorem}

\begin{proof}
The sequent $\Gsk$ is happy. So by \Cref{thm:happy}, its model is a $\Kmn$-model, and all formulas of $\Gsk$ are false in it. The first label of $\sq G$ is the label $\lb r$ from \Cref{a:start}, and $\labels rF$ is in~$\Gsk$. So $\fm F$ is false at~$\lb r$, and it is not a theorem of $\Kmn$ by \Cref{thm:kripke}.
\end{proof}

\section{Soundness}
\label{sec:soundness}

We have to show that all learned sequents are strongly provable. Note that loops are only used in the search. They are never part of a proof, since the learned sequents are trees.

\begin{lemma}[Shortening]\label{lem:shorten}
Let $\sq G$ contain a path from $\lb x$ to $\lb z$ of length $l$ with $l\ge n$ and $l\equiv n$, and let $\lb{v_1},\ldots,\lb{v_{m-1}}$ be fresh. If\/ $\sq G,\accs x{v_1},\accs{v_1}{v_2},\ldots,\accs{v_{m-1}}z$ is provable in $\labK$, then so is~$\sq G$.
\end{lemma}

\begin{proof}
We apply $\Rmn$ to the first $n$ atoms of the path. The premise contains $\sq G$ and a path from $\lb x$ to $\lb z$ of length $l-(n-m)$. We repeat this as long as the length of the path is at least~$n$. Since $l\equiv n\equiv m$, we end with a sequent $\sq H\supseteq\sq G$ that contains a path from $\lb x$ to $\lb z$ of length~$m$. If we replace $\lb{v_1},\ldots,\lb{v_{m-1}}$ in $\sq G,\accs x{v_1},\ldots,\accs{v_{m-1}}z$ by the inner labels of this path, then we get a subset of~$\sq H$. So $\sq H$ is provable by \Cref{lem:subst}, and hence $\sq G$ is provable.
\end{proof}

\begin{lemma}[Transfer]\label{lem:transfer}
If $\sq K$ is strongly provable and $\sq K\into\sq H$, then $\sq H$ is strongly provable. In particular, if all sequents in $\LP$ are strongly provable, then every blocked sequent is strongly provable.
\end{lemma}

\begin{proof}
Let $\hm\colon\sq K\to\sq H$ be a homomorphism, and let $\sq H'$ be a stretching of~$\sq H$. Let $\lb y$ be a child of $\lb x$ in~$\sq K$. In $\sq H$ there is a path of some length $l\ge1$ with $l\equiv1$ from $\hmof x$ to~$\hmof y$. In $\sq H'$, each of its atoms has been replaced by a path whose length is congruent to~$1$. So the length of the resulting path from $\hmof x$ to $\hmof y$ in~$\sq H'$ is also congruent to~$1$. Let $\sq K'$ be the stretching of $\sq K$ in which $\accs xy$ is replaced by a path of this length, for every child $\lb y$ of every~$\lb x$. We can extend $\hm$ to the inner labels of these paths, such that $\sq K'\hm\subseteq\sq H'$. Since $\sq K'$ is provable, $\sq H'$ is provable by \Cref{lem:subst}. The second statement follows because the stretchings of axiomatic sequents are axiomatic, and hence provable.
\end{proof}

\begin{lemma}\label{lem:deadend}
Let all sequents in $\LP$ be strongly provable. Let $\sq K$ be a nice sequent, let $\dlt$ be either a formula $\labels x{\BOX A}$ in~$\sq K$, or a path $\pth{\lb{x_0},\ldots,\lb{x_n}}$ in $\sq K$, and let $\sq K^+$ be as in \Cref{def:premise}. If there is a semi-saturation tree for~$\sq K^+$ that adds formulas only at new labels, and whose leaves are all blocked, then $\sq K$ is strongly provable. In particular, this is the case if $\sq K$ is open and all premise sequents of $\sq K$ at $\dlt$ are blocked.
\end{lemma}

\begin{proof}
Let $\sq K'$ be a stretching of~$\sq K$. We have to show that $\sq K'$ is provable. Let $\sq K^{+\prime}$ be the stretching of $\sq K^+$ in which the atoms of $\sq K$ are stretched as in~$\sq K'$, the atoms inside of the copy $\treeofy z$ (if $\dlt$ is a path) are stretched in the same way as their originals, and the other new atoms remain unchanged, i.e., $\accs xy$ or $\accs{v_0}{v_1},\ldots,\accs{v_{m-1}}z$, respectively. The rules in the semi-saturation tree for $\sq K^+$ only add formulas at new labels. So the rule $\DIA$ only uses these unchanged atoms. Therefore, the same rules can be applied to~$\sq K^{+\prime}$, and we get a derivation tree whose leaves are stretchings of the leaves of the semi-saturation tree. All of them are provable by \Cref{lem:transfer}, because the leaves of the semi-saturation tree are blocked. So $\sq K^{+\prime}$ is provable, since $\cutr$ is admissible.

If $\dlt$ is a formula, then $\sq K'$ is the conclusion of $\BOX$ with premise~$\sq K^{+\prime}$. So $\sq K'$ is provable. Now let $\dlt=\pth{\lb{x_0},\ldots,\lb{x_n}}$. Let $\sigma$ map all labels in $\treeofy z$ and the inner labels of the stretched atoms in $\treeofy z$ to their originals, and all other labels to themselves. In particular, $\sigma(\lb z)=\lb{x_n}$. Then
\[
\sq K^{+\prime}\sigma=\sq K',\accs{v_0}{v_1},\ldots,\accs{v_{m-1}}{x_n}\;,
\]
and this sequent is provable by \Cref{lem:subst}. The path $\dlt$ consists of $n$ atoms. Each of them has become a path whose length is at least~$1$ and congruent to~$1$. So in $\sq K'$ we have a path from $\lb{x_0}$ to $\lb{x_n}$ of length $l\ge n$ with $l\equiv n$. Hence, $\sq K'$ is provable by \Cref{lem:shorten}.
\end{proof}

\begin{theorem}\label{thm:sound}
All sequents in $\LP$ are strongly provable at any time. If \Cref{alg:search} terminates in \Cref{a:start}, then $\labels rF$ is provable in $\labK$, and $\fm F$ is a theorem of~$\Kmn$.
\end{theorem}

\begin{proof}
At the beginning $\LP$ is empty. Now let all sequents in $\LP$ be strongly provable, and let $\sq G$ with $\dlt$ be a dead end. By \Cref{lem:unloop}, all premise sequents of $\sq G_\dlt$ at $\dlt'$ are blocked. So $\sq G_\dlt$ is strongly provable by \Cref{lem:deadend}. If all sequents $\sq H_1,\ldots,\sq H_l$ in \Cref{a:start} are blocked, then they are provable by \Cref{lem:transfer}. Since they are a semi-saturation of $\labels rF$, also $\labels rF$ is provable, and $\fm F$ is a theorem by \Cref{thm:labK}.
\end{proof}

\begin{theorem}\label{thm:main}
Let $1\le m<n$. Then \Cref{alg:search} is a decision procedure for $\Kmn$ that yields, for every formula~$\fm F$, either a proof of $\labels rF$ in $\labK$ or a finite $\Kmn$-model in which $\fm F$ is false at some world.
\end{theorem}

\begin{proof}
By \Cref{thm:term,thm:complete,thm:sound}. The proof of $\labels rF$ is constructed as in the proofs in this section, and the applications of $\cutr$ can be eliminated as in the proof of \Cref{thm:cut}.
\end{proof}

\section{Pseudo-Dense Logics}
\label{sec:dense}

In this section, we fix $m$ and $n$ with $m>n\ge0$, and a formula~$\fm F$. Now the axiom makes paths longer, and not shorter. This bears some good news and some bad news. The bad news is that a relational atom in a learned sequent cannot stand for a longer path any more, because the frame property does not turn a path that is longer than $n$ into a path of length~$m$. This means that we have to distinguish all lengths, and therefore Kruskal's Theorem cannot be applied, which means that the termination argument of \Cref{sec:termination} does not work. However, the good news is that we do not need Kruskal's Theorem.

When we go along a path, the modal depth of the formulas that matter becomes smaller, and this remains true if a path is replaced by a longer one. So we can bound the height of the sequents by the modal depth of~$\fm F$. We will see that in this case the loops are never wrong, and that nothing has to be learned.

Here, the \defn{modal depth} of a formula is the maximal number of nested modalities in it, and we fix $d$ to be the modal depth of~$\fm F$.

\begin{definition}[Level, nice sequent]\label{def:level}
If the labels of a sequent $\sq G$ form a finite tree with respect to~$\grel G$, then the \defn{level} of a label $\lb x$, denoted by $\lev x$, is the distance from the root to~$\lb x$. In this section, $\sq G$ is called \defn{nice} if{f} its labels form a finite tree with $\lev x\le d$ for all $\lb x\in\labelsof G$, and all formulas at $\lb x$ are relevant formulas of modal depth at most $d-\lev x$. We say that these formulas are \defn{allowed} at level~$\lev x$. \emph{Semi-saturation} is defined as in \Cref{def:semisat}, but we have $\labels xA$ or $\labels x{\nop A}$ only for the formulas $\fm A$ that are allowed at level~$\lev x$, and $\cutr$ is only applied to such formulas.
\end{definition}

If $\fm{\BOX A}$ or $\fm{\DIA A}$ is allowed at level~$i$, then $i<d$, and $\fm A$ is allowed at level~$i+1$. So the rules $\BOX$ and $\DIA$ only add formulas that are allowed. If a label is copied to a higher level, then we have to remove some formulas:

\begin{definition}[Copy at level $j$, homomorphism]\label{def:cut}
Let $\lb x$ be a label of a nice sequent, and let $j\ge\lev x$. We write $\tcut jx$ for the copy of $\treeofy x$ whose root is at level~$j$, where we remove all labels whose level would be bigger than~$d$, and at each label all formulas that are not allowed at its new level. If $j>d$, then $\tcut jx$ is empty. In this section, a \defn{homomorphism} $\hm$ between trees maps the root to the root and children to children, i.e., if $\lb y$ is a child of~$\lb x$, then $\hmof y$ is a child of~$\hmof x$, and we have $\lb x\lbleq\hmof x$ for all labels~$\lb x$.
\end{definition}

If there is a homomorphism from $\tcut jx$ to $\tcut jy$, then for every $j'\ge j$, its restriction is a homomorphism from $\tcut{j'}x$ to~$\tcut{j'}y$. The following definition replaces \Cref{def:desc}.

\begin{definition}\label{def:ddesc}
For labels $\lb x$ and $\lb y$ of a nice sequent $\sq G$, we define $\lb x\ddesc\lb y$ if{f} $\lev x=d$, or $\lev y\le\lev x+1$ and there is a homomorphism from $\tcut{\lev x+1}y$ to $\treeofy c$ for some child $\lb c$ of~$\lb x$. We define $\Gst$ to be obtained from $\sq G$ by adding all atoms $\accs xy$ with $\lb x\ddesc\lb y$. As before, the atoms of $\Gst$ that are not in $\sq G$ are called \defn{loops}.
\end{definition}

So $\lb y$ could be a child of $\lb x$ if everything that matters of $\treeofy y$ can already be found in the tree of a child of~$\lb x$. If $\lb y$ is a child of $\lb x$, then clearly $\lb x\ddesc\lb y$. Demands are defined as in \Cref{def:demand}, for the whole sequent~$\Gst$. For $n=0$, a demand $\pth{\lb{x_0}}$ is happy if{f} there is a cycle of length $m$ through~$\lb{x_0}$ in~$\Gst$.

\begin{lemma}\label{lem:dhappy}
Let $\sq G$ be nice, semi-saturated and not axiomatic. If all demands of $\Gst$ are happy, then $\Gst$ is happy.
\end{lemma}

\begin{proof}
We only have to show that the formulas $\labels x{\DIA A}$ are happy in~$\Gst$. Let $\labels x{\DIA A}\in\sq G$ and $\lb x\ddesc\lb y$. Then $\lev x<d$, since $\fm{\DIA A}$ is allowed at~$\lb x$. So there is a homomorphism from $\tcut{\lev x+1}y$ to $\treeofy c$ for some child $\lb c$ of~$\lb x$, and we have $\labels cA\in\sq G$. The formula $\fm A$ is allowed at level $\lev x+1$, and therefore also at~$\lb y$. If we had $\labels y{\nop A}\in\sq G$, then $\fm{\nop A}$ would also be at the root of~$\tcut{\lev x+1}y$, and hence at~$\lb c$. But $\sq G$ is not axiomatic. So we have $\labels yA\in\sq G$.
\end{proof}

The next lemma is the reason why loops are never wrong. For every path in $\Gst$ that starts at $\lb{x_0}$, there is a real path in the tree of~$\lb{x_0}$ that looks the same, as long as it does not go beyond level~$d$.

\begin{lemma}\label{lem:real}
Let $\sq G$ be nice, let $\lb{x_0}\ddesc\lb{x_1}\ddesc\cdots\ddesc\lb{x_l}$ in $\sq G$, and let $i=\lev{x_0}$. If $i+l\le d$, then there are labels $\lb{c_0},\lb{c_1},\ldots,\lb{c_l}$ with $\lb{c_0}=\lb{x_0}$, such that each $\lb{c_{j+1}}$ is a child of $\lb{c_j}$, and there is a homomorphism from $\tcut{i+j}{x_j}$ to $\treeofy{c_j}$ for every~$j$.
\end{lemma}

\begin{proof}
We use induction on~$j$. For $j=0$ this is trivial. Let $j<l$, and let $\hm\colon\tcut{i+j}{x_j}\to\treeofy{c_j}$ be given. We have $\lev{x_j}\le i+j<d$. So $\lb{x_j}\ddesc\lb{x_{j+1}}$ yields a child $\lb c$ of~$\lb{x_j}$ and a homomorphism from $\tcut{\lev{x_j}+1}{x_{j+1}}$ to~$\treeofy c$. Its restriction is a homomorphism from $\tcut{i+j+1}{x_{j+1}}$ to $\tcut{i+j+1}c$. The latter is a part of~$\tcut{i+j}{x_j}$, and $\hm$ maps it to $\treeofy{c_{j+1}}$ for some child $\lb{c_{j+1}}$ of~$\lb{c_j}$.
\end{proof}

\begin{lemma}\label{lem:top}
If $\pth{\lb{x_0},\ldots,\lb{x_n}}$ is an unhappy path in~$\Gst$, then $\lev{x_0}+n<d$.
\end{lemma}

\begin{proof}
Suppose $\lev{x_0}+n\ge d$, and let $l=d-\lev{x_0}\le n$. By \Cref{lem:real} for the first $l$ steps, there are descendants $\lb{c_1},\ldots,\lb{c_l}$ of~$\lb{x_0}$ (and $\lb{c_0}=\lb{x_0}$), where $\lb{c_l}$ is at level~$d$. By \Cref{def:ddesc}, a label at level $d$ is in relation $\ddesc$ to every label of~$\sq G$. In particular, we have $\lb{c_l}\ddesc\lb{c_l}$ and $\lb{c_l}\ddesc\lb{x_n}$. So in $\Gst$ we can first go from $\lb{x_0}$ to~$\lb{c_l}$ in $l$ steps, then use the loop from $\lb{c_l}$ to itself $m-l-1$ times, and finally go from $\lb{c_l}$ to $\lb{x_n}$ in one step. This is possible because $l\le n<m$, and hence $m-l-1\ge0$. Altogether, we get the path $\pth{\lb{c_0},\lb{c_1},\ldots,\lb{c_l},\ldots,\lb{c_l},\lb{x_n}}$ from $\lb{x_0}$ to $\lb{x_n}$ of length $l+(m-l-1)+1=m$. So $\pth{\lb{x_0},\ldots,\lb{x_n}}$ is happy, which is a contradiction.
\end{proof}

The \emph{premise sequents} of $\sq G$ at an unhappy demand $\dlt$ are defined as in \Cref{def:premise}, with the following change for $\dlt=\pth{\lb{x_0},\ldots,\lb{x_n}}$. Let $i=\lev{x_0}$. Then $\lev{x_n}\le i+n<i+m$. In the definition of $\sq G^+$ in~\eqref{eq:gplus}, and in the rule $\branchr$ in~\eqref{eq:pathr}, we use $\tcut{i+m}{x_n}$ in place of~$\treeofy{x_n}$, and if $i+m>d$, then we only add the atoms $\accs{v_0}{v_1},\ldots,\accs{v_{d-i-1}}{v_{d-i}}$. So we do not exceed the level~$d$, and $\sq G^+$ is nice. As in \Cref{lem:premise}, no formulas are added at the labels of $\sq G$ and of~$\tcut{i+m}{x_n}$ in a premise sequent that is not axiomatic.

In order to show termination, we remove redundant branches:

\begin{definition}[Folded]\label{def:folded}
A nice sequent $\sq G$ is \defn{folded} if{f} there are no label $\lb x$ and two different children $\lb c$ and $\lb{c'}$ of $\lb x$ with a homomorphism from $\treeofy c$ to~$\treeofy{c'}$. If there are such labels, then we can remove $\treeofy c$ from~$\sq G$. We do this as long as possible, and denote the result by~$\foldof{\sq G}$.
\end{definition}

If $\sq G$ is semi-saturated, then so is $\foldof{\sq G}$. We have $\foldof{\sq G}\subseteq\sq G$, and there is a homomorphism from $\sq G$ to~$\foldof{\sq G}$, which maps $\treeofy c$ to $\treeofy{c'}$ whenever $\treeofy c$ is removed.

\needspace{15\baselineskip}  %
\begin{algorithm}[Proof search for pseudo-dense logics]\label{alg:dense}
Let $\fm F$ be a formula. We construct a tree of sequents, starting with its root~$\labels rF$.
\begin{enumerate}[(1)]
\item\label[step]{d:start} \textbf{Start.} The children of the root are the sequents $\foldof{\sq H}$ for the sequents $\sq H$ in a semi-saturation of~$\labels rF$.
\item\label[step]{d:stop} \textbf{Stop.} If all leaves are axiomatic, then terminate.\\ The formula $\fm F$ is \textbf{provable} in $\labK$.\\ Otherwise pick a leaf $\sq G$ that is not axiomatic. If $\Gst$ is happy, then terminate.\\ The formula $\fm F$ is \textbf{not provable}, and $\Gst$ defines a countermodel.
\item\label[step]{d:extend} \textbf{Extend.} Pick an unhappy demand $\dlt$ of~$\Gst$. The children of $\sq G$ are the sequents $\foldof{\sq H}$ for the premise sequents $\sq H$ of $\sq G$ at~$\dlt$. Go to \Cref{d:stop}.
\end{enumerate}
\end{algorithm}

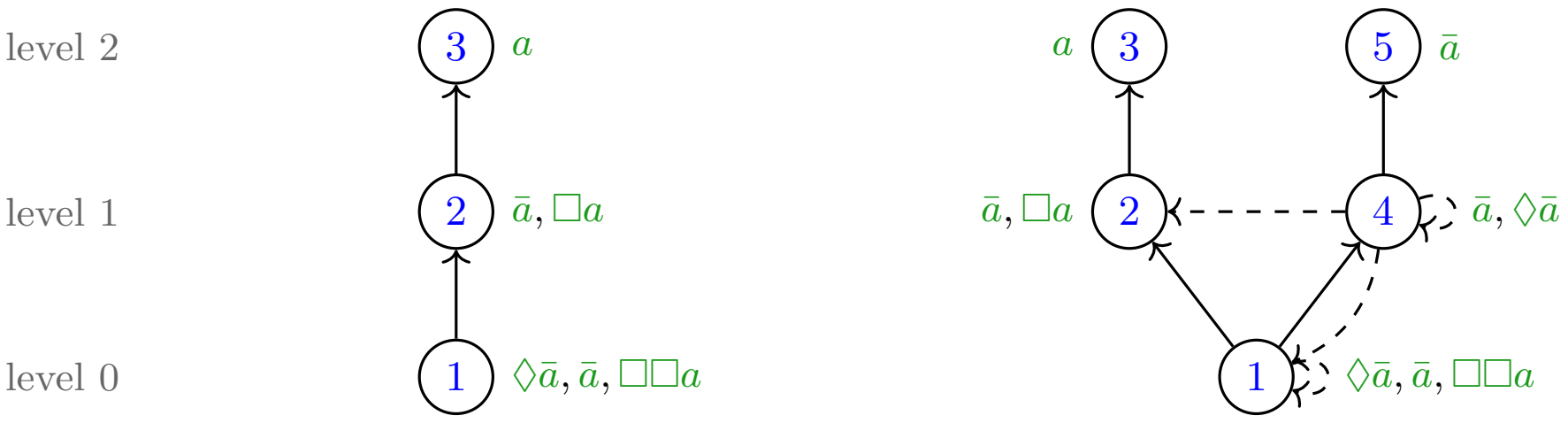
\begin{figure}[!t]
\centering
\begin{tikzpicture}[scale=.95]
\foreach \y/\n in {0/0,1.3/1,2.6/2} \node[fm,black!60] at (-3.1,\y) {level $\n$};
\begin{scope}
\node[nd] (1) at (0,0) {$\lb1$}; \node[fm,right=2pt of 1] {$\fm{\DIA\nop a},\fm{\nop a},\fm{\BOX\BOX a}$};
\node[nd] (2) at (0,1.3) {$\lb2$}; \node[fm,right=2pt of 2] {$\fm{\nop a},\fm{\BOX a}$};
\node[nd] (3) at (0,2.6) {$\lb3$}; \node[fm,right=2pt of 3] {$\fm a$};
\draw[Rr] (1)--(2); \draw[Rr] (2)--(3);
\end{scope}
\begin{scope}[xshift=6.3cm]
\node[nd] (1) at (0,0) {$\lb1$}; \node[fm,right=9pt of 1] {$\fm{\DIA\nop a},\fm{\nop a},\fm{\BOX\BOX a}$};
\node[nd] (2) at (-1,1.3) {$\lb2$}; \node[fm,left=2pt of 2] {$\fm{\nop a},\fm{\BOX a}$};
\node[nd] (3) at (-1,2.6) {$\lb3$}; \node[fm,left=2pt of 3] {$\fm a$};
\node[nd] (4) at (1,1.3) {$\lb4$}; \node[fm,right=9pt of 4] {$\fm{\nop a},\fm{\DIA\nop a}$};
\node[nd] (5) at (1,2.6) {$\lb5$}; \node[fm,right=2pt of 5] {$\fm{\nop a}$};
\draw[Rr] (1)--(2); \draw[Rr] (2)--(3); \draw[Rr] (1)--(4); \draw[Rr] (4)--(5);
\draw[Ff] (4)--(2); \draw[Ff] (4) to[out=20,in=-20,looseness=5] (4); \draw[Ff] (1) to[out=20,in=-20,looseness=5] (1); \draw[Ff] (4) to[bend left=30] (1);
\end{scope}
\end{tikzpicture}
\caption{The search for $\fm{\DIA\nop a\OR\BOX\BOX a}$ in $\K^2_1$, before and after the macro-rule~$\branchr$. Dashed arrows are the additional atoms in the countermodel. In addition, there is an arrow from $\lb3$ and from $\lb5$ to every label.}
\label{fig:dense}
\end{figure}

\begin{example}\label{ex:dense}
Let $m=2$ and $n=1$. The formula $\fm F=\fm{\DIA\nop a\OR\BOX\BOX a}$ is not a theorem of $\K^2_1$. We have $d=2$. \Cref{fig:dense} shows a run of the algorithm. After two extensions for $\labels1{\BOX\BOX a}$ and $\labels2{\BOX a}$, all formulas are happy, but the path $\pth{\lb1,\lb2}$ is unhappy. So $\branchr$ adds a new label $\lb4$ and a copy $\lb5$ of $\lb2$ at level~$2$, where only the formula $\fm{\nop a}$ is left. We choose the premise sequent with $\labels4{\DIA\nop a}$. Now everybody is happy, because we have $\lb1\ddesc\lb4\ddesc\lb2$ and $\lb4\ddesc\lb4$.
\end{example}

\begin{lemma}\label{lem:folded}
\begin{enumerate}[(a)]
\item\label{i:foldbij} If $\sq G$ is folded, then the only homomorphism from $\sq G$ to $\sq G$ is the identity.
\item\label{i:foldfin} Up to renaming of labels, there are only finitely many folded sequents.
\end{enumerate}
\end{lemma}

\begin{proof}
\ref{i:foldbij} Suppose that $\hm\colon\sq G\to\sq G$ is a homomorphism that is not the identity, and let $\lb x$ be a label of smallest possible level with $\hmof x\ne\lb x$. Then $\lb x$ is not the root, and for the parent $\lb p$ of $\lb x$ we have $\hmof p=\lb p$. So $\hmof x$ is also a child of~$\lb p$, and $\hm$ gives us a homomorphism from $\treeofy x$ to~$\treeofy{\hmof x}$. But $\sq G$ is folded.

\ref{i:foldfin} By induction on $d-i$, we show that there are only finitely many possibilities for the tree $\treeofy x$ of a label $\lb x$ at level~$i$. There are only finitely many possibilities for the formulas at~$\lb x$, and for the trees of its children, by induction hypothesis. No two children of $\lb x$ have the same tree up to renaming, because $\sq G$ is folded.
\end{proof}

\begin{lemma}\label{lem:grow}
Let $\sq G$ be folded, semi-saturated and not axiomatic, let $\dlt$ be an unhappy demand of $\Gst$, and let $\sq H$ be a premise sequent of $\sq G$ at $\dlt$ that is not axiomatic. Then there is no homomorphism from $\sq H$ to~$\sq G$.
\end{lemma}

\begin{proof}
Suppose that $\hm\colon\sq H\to\sq G$ is a homomorphism. We have $\sq G\subseteq\sq H$. So by \Cref{lem:folded}\ref{i:foldbij}, $\hm$ is the identity on~$\sq G$.

If $\dlt=\labels x{\BOX A}$, then the new label $\lb y$ is a child of $\lb x$ with~$\fm A$. So $\hmof y$ is a child of $\lb x$ in $\sq G$ with $\fm A$, and $\dlt$ is happy, which is a contradiction.

Now let $\dlt=\pth{\lb{x_0},\ldots,\lb{x_n}}$ and $i=\lev{x_0}$. Let $\lb{c_j}=\hmof{v_j}$ for all new labels~$\lb{v_j}$, and $\lb{c_0}=\lb{x_0}$. Then each $\lb{c_{j+1}}$ is a child of~$\lb{c_j}$. If $i+m\le d$, then $\hm$ yields a homomorphism from $\tcut{i+m}{x_n}$ to $\treeofy c$ for the child $\lb c=\hmof z$ of~$\lb{c_{m-1}}$. Since $\lev{c_{m-1}}+1=i+m$, we have $\lb{c_{m-1}}\ddesc\lb{x_n}$. So $\pth{\lb{x_0},\lb{c_1},\ldots,\lb{c_{m-1}},\lb{x_n}}$ is a path of length~$m$ in~$\Gst$. If $i+m>d$, then the last new label is $\lb{v_{d-i}}$, and $\lb{c_{d-i}}$ is at level~$d$. As in the proof of \Cref{lem:top}, it follows from \Cref{def:ddesc} that $\lb{c_{d-i}}\ddesc\lb{c_{d-i}}$ and $\lb{c_{d-i}}\ddesc\lb{x_n}$. Since $d-i<m$, we get a path $\pth{\lb{x_0},\lb{c_1},\ldots,\lb{c_{d-i}},\ldots,\lb{c_{d-i}},\lb{x_n}}$ of length~$m$ in~$\Gst$, where the loop from $\lb{c_{d-i}}$ to itself is used $m-(d-i)-1$ times. In both cases, $\dlt$ is happy, which is a contradiction.
\end{proof}

\begin{theorem}\label{thm:dense}
Let $m>n\ge0$. Then \Cref{alg:dense} terminates for every formula~$\fm F$. If all leaves are axiomatic, then $\labels rF$ is provable in $\labK$, and $\fm F$ is a theorem of~$\Kmn$. Otherwise, the model of $\Gst$ is a finite $\Kmn$-model in which $\fm F$ is false at some world.
\end{theorem}

\begin{proof}
\emph{Termination.} Suppose that the algorithm does not terminate. Every sequent has only finitely many premise sequents. So by K\H{o}nig's Lemma, there is an infinite branch $\sq G_0,\sq G_1,\sq G_2,\ldots$ of folded sequents that are not axiomatic, where $\sq G_{j+1}=\foldof{\sq H_j}$ for some premise sequent $\sq H_j$ of~$\sq G_j$. We have homomorphisms from $\sq G_j$ to $\sq H_j$, because $\sq G_j\subseteq\sq H_j$, and from $\sq H_j$ to~$\sq G_{j+1}$. By \Cref{lem:folded}\ref{i:foldfin} there are $i<j$ such that $\sq G_i$ and $\sq G_j$ are the same up to renaming. So there is a homomorphism from $\sq H_i$ via $\sq G_{i+1}$ and $\sq G_j$ to~$\sq G_i$. This contradicts \Cref{lem:grow}.

\emph{Completeness.} If the algorithm terminates with a happy~$\Gst$, then its model is a finite $\Kmn$-model in which $\fm F$ is false at the root, by \Cref{thm:happy}.

\emph{Soundness.} We show that if all children of $\sq G$ in the tree of sequents are provable, then so is~$\sq G$. If all leaves are axiomatic, then it follows that the root $\labels rF$ is provable. For \Cref{d:start} this is clear, by weakening and because $\cutr$ is admissible. Now consider \Cref{d:extend}. By weakening, all premise sequents of $\sq G$ at $\dlt$ are provable, and so $\sq G^+$ is provable. If $\dlt$ is a formula, then $\sq G$ follows by~$\BOX$. Let $\dlt=\pth{\lb{x_0},\ldots,\lb{x_n}}$ and $i=\lev{x_0}$. By \Cref{lem:top} we have $i+n<d$. So by \Cref{lem:real}, there is a real path $\pth{\lb{c_0},\lb{c_1},\ldots,\lb{c_n}}$ in $\sq G$ with $\lb{c_0}=\lb{x_0}$, and a homomorphism $\hm\colon\tcut{i+n}{x_n}\to\treeofy{c_n}$. We apply the rule $\Rmn$ to this path. Its premise is
\[
\sq G'=\sq G,\accs{x_0}{v_1},\accs{v_1}{v_2},\ldots,\accs{v_{m-1}}{c_n}\;.
\]
Let $\sigma$ be the restriction of $\hm$ to $\tcut{i+m}{x_n}$, and the identity on all other labels. In particular, $\sigma(\lb z)=\lb{c_n}$. Then we have $\sq G^+\sigma\subseteq\sq G'$, even in the case when $i+m>d$. Hence, $\sq G'$ is provable by \Cref{lem:subst}, and therefore $\sq G$ is provable.
\end{proof}

\section{Sets of Axioms}
\label{sec:sets}

Let us now discuss what happens if we have a logic with several of these axioms at the same time. Let $\axset$ be a set of pairs $(m,n)$ with $m\ge1$, $n\ge0$ and $m\ne n$. (We leave out the case $m=0$ because of \Cref{rem:mzero}.) We write $\KSig$ for the logic that is obtained from $\K$ by adding the axiom $\axmn$ for every $(m,n)\in\axset$. A frame is a \defn{$\KSig$-frame} if{f} it is a $\Kmn$-frame for all $(m,n)\in\axset$. Let $\labS$ be the system that has the rule $\Rmn$ for every $(m,n)\in\axset$, together with the logical rules in \Cref{fig:labK}. \Cref{thm:kripke} and everything in \Cref{sec:prelims} also holds for $\KSig$ and~$\labS$, with the same proofs, where a sequent is happy if all its paths are happy for all $(m,n)\in\axset$. We say that $(m,n)$ is \emph{pseudo-transitive} if $m<n$, and \emph{pseudo-dense} if $m>n$. \Cref{tab:sets} is a summary of what we know.

\begin{figure}[!t]
\centering\small
\renewcommand{\arraystretch}{1.15}
\newcommand{\rowsep}{\\[.7ex]\hline\rule{0pt}{2.9ex}}
\begin{tabular}{@{}lll@{}}
\hline\rule{0pt}{2.7ex}%
\textbf{the set $\axset$} & \textbf{proof search} & \textbf{result}\rowsep
contains only pseudo-dense axioms & \Cref{sec:dense} & \Cref{thm:setdense}\rowsep
contains at least one pseudo-transitive axiom, & \Crefrange{sec:search}{sec:soundness}, & \Cref{thm:settrans}\\
and $m\ge a$ for all pseudo-dense $(m,n)\in\axset$ with $n\ge1$ & with $\equiv$ modulo $b-a$ & \rowsep
contains reflexivity, i.e., $(1,0)\in\axset$ & one of the two above & \Cref{cor:refl}\rowsep
contains at least one pseudo-transitive axiom, & \emph{open} & \Cref{ex:open}\\
and $m<a$ for some pseudo-dense $(m,n)\in\axset$ with $n\ge1$, & & \\
and $(1,0)\notin\axset$ & & \\[.7ex]\hline
\end{tabular}
\caption{Sets $\axset$ of axioms. Here, $(a,b)$ is the pseudo-transitive axiom in $\axset$ with the smallest~$a$, and if there are several of them, then the one with the smallest~$b$.}
\label{tab:sets}
\end{figure}

\subsection{Only Pseudo-Dense Axioms}

\begin{theorem}\label{thm:setdense}
Let $\axset$ be a finite set of pseudo-dense axioms. Then \Cref{alg:dense}, with the demands $\pth{\lb{x_0},\ldots,\lb{x_n}}$ for all $(m,n)\in\axset$, is a decision procedure for~$\KSig$ that yields for every formula either a proof in $\labS$ or a finite countermodel.
\end{theorem}

\begin{proof}
The definition of $\ddesc$ does not depend on $m$ and~$n$. The proofs in \Cref{sec:dense} look at only one demand at a time, and for a demand that comes from $(m,n)\in\axset$, they only use $m>n$ and the rule~$\Rmn$. There are only finitely many demands in each~$\Gst$. So all proofs remain the same.
\end{proof}

\subsection{Pseudo-Transitive Axioms, Alone or with Pseudo-Dense Ones}

Now let $\axset$ contain at least one pseudo-transitive axiom. In \Cref{sec:search}, a relational atom in a learned sequent stands for all paths whose length is congruent to~$1$ modulo~$n-m$. If there are several axioms, we have to choose one modulus for all of them. Let $(a,b)\in\axset$ be the pseudo-transitive axiom with the smallest~$a$, and if there are several of them, then the one with the smallest~$b$. (What we need is that $a$ is minimal. For~$b$, we could take any number $b>a$ with $(a,b)\in\axset$.) From now on, $i\equiv j$ means that $i$ and $j$ are congruent modulo~$b-a$.
We consider the following condition on~$\axset$:
\begin{equation}
  \label{eq:cond}
  \mbox{$m\ge a$\quad for all pseudo-dense $(m,n)\in\axset$ with $n\ge1$.}
\end{equation}
This is a condition on the pseudo-dense axioms $(m,n)$ with $n\ge1$ only. So it is satisfied if $\axset$ does not contain any such axiom. It is also satisfied if $a=1$, because we have $m\ge1$ for all $(m,n)\in\axset$. This means that there is no restriction on the pseudo-dense axioms if $\axset$ contains $(1,b)$ for some $b\ge2$, for example the transitivity axiom $(1,2)$. The following lemma replaces \Cref{lem:shorten}, and it is the only place where we need \Cref{eq:cond}.

\begin{lemma}\label{lem:setshorten}
Let $\axset$ satisfy \Cref{eq:cond}, let $(a,b)\in\axset$ be the pseudo-transitive axiom chosen above, and let $(m,n)\in\axset$. Let $\sq G$ contain a path from $\lb x$ to $\lb z$ of length~$l$, where $l\ge n$ and $l\equiv n$ if $n\ge1$, and $l=0$ if $n=0$. Let $\lb{v_1},\ldots,\lb{v_{m-1}}$ be fresh. If\/ $\sq G,\accs x{v_1},\accs{v_1}{v_2},\ldots,\accs{v_{m-1}}z$ is provable in $\labS$, then so is~$\sq G$.
\end{lemma}

\begin{proof}
For $n=0$ this is the rule~$\Rxx m0$. Let $n\ge1$. Since $l\ge n$ and $l\equiv n$ modulo~$b-a$, we have $l=n+i(b-a)$ for some $i\ge0$. First we apply $\Rmn$ to the first $n$ atoms of the path. The premise contains a path from $\lb x$ to $\lb z$ of length $m+i(b-a)$. We have $m\ge a$, because of \Cref{eq:cond} if $(m,n)$ is pseudo-dense, and because of the choice of $a$ if it is pseudo-transitive. So as long as the length of the path is bigger than~$m$, it is at least $a+(b-a)=b$. Then we can apply $\Rxx ab$ to the first $b$ atoms, and the path becomes shorter by~$b-a$. After $i$ such steps we have a path from $\lb x$ to $\lb z$ of length~$m$, and we can conclude as in the proof of \Cref{lem:shorten}.
\end{proof}

\begin{theorem}\label{thm:settrans}
Let $\axset$ be a finite set that contains a pseudo-transitive axiom and satisfies \Cref{eq:cond}. Then \Cref{alg:search}, with $\equiv$ modulo $b-a$ and with the demands $\pth{\lb{x_0},\ldots,\lb{x_n}}$ for all $(m,n)\in\axset$, is a decision procedure for~$\KSig$ that yields for every formula either a proof in $\labS$ or a finite countermodel.
\end{theorem}

\begin{proof}
The definition of homomorphisms, learned sequents, and $\pdesc$, as well as the Copy \Cref{lem:copy} do not mention the axioms, except for the modulus. Each demand $\pth{\lb{x_0},\ldots,\lb{x_n}}$ belongs to some $(m,n)\in\axset$, and we use this $m$ in the macro-rule $\branchr$ and in the definition of attached witnesses. If $n=0$, then the demand is~$\pth{\lb{x_0}}$, the macro-rule adds a path of length $m$ from $\lb{x_0}$ to a copy of~$\lb{x_0}$, and in \Cref{con:unloop} we have $\sq G_\dlt=\sq G$. With this, the proofs in \Cref{sec:demands,sec:termination} remain the same, because each of them looks at only one demand at a time, and $\Gsk$ has only finitely many demands. Completeness follows as before. In the proof of \Cref{lem:deadend}, we use \Cref{lem:setshorten} in place of \Cref{lem:shorten}. The path in $\sq K'$ consists of $n$ stretched atoms. So its length is at least $n$ and congruent to~$n$, and it is $0$ if $n=0$.
\end{proof}

\begin{corollary}\label{cor:refl}
If $(1,0)\in\axset$, then we have a decision procedure as in \Cref{thm:setdense} or \Cref{thm:settrans}, for every finite~$\axset$.
\end{corollary}

\begin{proof}
If $(1,0)\in\axset$, then all $\KSig$-frames are reflexive, and every path can be made longer by repeating a world. So we can remove all other pseudo-dense axioms from $\axset$, without changing the $\KSig$-frames. If pseudo-transitive axioms are left, then \Cref{eq:cond} is satisfied. Otherwise we have only pseudo-dense axioms.
\end{proof}

\subsection{Infinite Sets of Axioms}

We have assumed that $\axset$ is finite. This is not a restriction:

\begin{proposition}\label{prop:finite}
Let $\axset$ be an infinite set that contains only pseudo-dense axioms, or that contains a pseudo-transitive axiom and satisfies \Cref{eq:cond}. Then there is a finite $\axset_0\subseteq\axset$ of the same kind, such that the $\K_{\axset_0}$-frames are exactly the $\KSig$-frames.
\end{proposition}

\begin{proof}
In both cases we use Dickson's Lemma, which says that the componentwise order on $\Nat^k$ is a well-quasi-order. So for each of the orders $\preceq$ defined below, there are finitely many axioms, such that for each axiom $(m,n)$ under consideration there is one of them with $(m',n')\preceq(m,n)$.

First, let $\axset$ contain only pseudo-dense axioms. Let $(m_0,n_0)\in\axset$ be an axiom with the smallest possible~$n_0$, and let $e=m_0-n_0$. We define $(m',n')\preceq(m,n)$ if{f} $n'\le n$ and $m'-n'\le m-n$ and $m'-n'\equiv m-n$ modulo~$e$. Let $\axset_0$ consist of $(m_0,n_0)$ and finitely many axioms as above. Now let $(m,n)\in\axset$ and $(m',n')\in\axset_0$ with $(m',n')\preceq(m,n)$. In a $\K_{\axset_0}$-frame, we take a path of length~$n$. We can use $(m',n')$ to get a path of length $n+(m'-n')\le m$ with the same endpoints, and then we use $(m_0,n_0)$ several times, until we get a path of length~$m$. This is possible, because all these paths have length at least $n\ge n_0$, and the difference to $m$ is always a multiple of~$e$.

Now let $\axset$ contain a pseudo-transitive axiom, let $(a,b)$ be as above, and let $e=b-a$. In a $\K^a_b$-frame, a path of length $l+e$ with $l\ge a$ can be replaced by a path of length~$l$. We put $(a,b)$ into~$\axset_0$, and in addition finitely many axioms from each of the following three groups, where $\equiv$ is modulo~$e$ again.
\begin{itemize}
\item \emph{Pseudo-transitive axioms.} We define $(m',n')\preceq(m,n)$ if{f} $m'\le m$ and $n'-m'\le n-m$ and $n'-m'\equiv n-m$. In this case, a path of length $n=m+(n-m)$ can be replaced by one of length $m+(n'-m')$, by using $(a,b)$ several times, since $m\ge a$. This length is at least~$n'$. So we can use $(m',n')$, and get a path of length~$m$.
\item \emph{Pseudo-dense axioms with $n\ge1$.} We define $(m',n')\preceq(m,n)$ if{f} $n'\le n$ and $m'-n'\equiv m-n$. In this case, we take a path of length~$n$, and use $(m',n')$ exactly $1+je$ times, where $j$ is large enough. We get a path whose length is at least $m$ and congruent to~$m$. Since $m\ge a$ by \Cref{eq:cond}, we can use $(a,b)$ to get a path of length~$m$.
\item \emph{Axioms $(m,0)$.} Cycles can be composed. So it suffices to take finitely many of these axioms, such that every $m$ with $(m,0)\in\axset$ is a sum of numbers $m'$ with $(m',0)\in\axset_0$.\qedhere
\end{itemize}
\end{proof}


\section{Conclusion}
\label{sec:open}

In this paper we have given a proof search based decision procedure for pseudo-transitive and pseudo-dense modal logics, such that we obtain as output for a given formula either a proof or a finite countermodel. The  pseudo-transitive case needs Kruskal's tree theorem, and the pseudo-dense case terminates because the modal depth of the given formula determines the size of the search space. We also showed for which sets of axioms of shape~\eqref{eq:axmn} our method can be applied.

In a future work we would like to investigate the complexity of the decision problems, and we would like to investigate for what other logics the here discussed method can be applied.

Furthermore, we would like to find decision procedures for the sets $\axset$ of axioms~\eqref{eq:axmn} that are not covered by our algorithm. These are those that contain at least one  pseudo-transitive axiom and violate \Cref{eq:cond}, and that do not contain~$(1,0)$. For these sets, we do not know whether the logic $\KSig$ is decidable. The following example explains the problem.
<
\begin{example}\label{ex:open}
The smallest example is $\axset=\set{(2,1),(3,4)}$, i.e., density together with the axiom saying that $\fm{\BOX^3A}$ implies~$\fm{\BOX^4A}$. Here we have $a=3$ and $b-a=1$. In order to apply Kruskal's Theorem, a relational atom in a learned sequent has to stand for paths of many different lengths, as in \Cref{sec:search}. Suppose that $\accs xz$ stands for a path of length~$3$. The axiom $(2,1)$ demands a path of length~$2$ from $\lb x$ to~$\lb z$ in $\sq G_\dlt$. But if the path from $\lb x$ to $\lb z$ has length~$3$, then the two axioms only give us paths of length at least~$3$. So \Cref{lem:setshorten} fails, and we could learn sequents that are not strongly provable. Alternatively, we can say that a relational atom stands for exactly one step, as in \Cref{sec:dense}. But then the modal depth does not give us a bound, because $(3,4)$ makes paths shorter, and Kruskal's Theorem cannot be applied. For $k\ge1$, let $\sq K_k$ be a chain $\accs{x_0}{x_1},\ldots,\accs{x_{k-1}}{x_k}$ with $\labels{x_0}a$ and $\labels{x_k}b$ and no other formulas. If homomorphisms map children to children, then we have $\sq K_i\ninto\sq K_j$ for all $i\ne j$.
\end{example}

\bibliographystyle{plainurl}
\bibliography{references}

\end{document}